\documentclass[10pt, conference]{IEEEtran}

 \IEEEoverridecommandlockouts
\usepackage{cite}
\usepackage{amsmath,amssymb,amsfonts}
\usepackage{algorithmic}
\usepackage{graphicx}
\usepackage{textcomp}
\usepackage{listings}
\usepackage{diagbox}
\usepackage{url}
\usepackage{multirow}
\usepackage{multicol}
\usepackage{balance}
\usepackage{color}
\usepackage{tabularray}
\usepackage{subcaption}
\usepackage{csquotes}
\usepackage{enumerate}
\usepackage{enumitem}
\usepackage{xcolor}
\usepackage{soul}

\def\BibTeX{{\rm B\kern-.05em{\sc i\kern-.025em b}\kern-.08em
    T\kern-.1667em\lower.7ex\hbox{E}\kern-.125emX}}
\usepackage{algorithmic}
\usepackage[font=scriptsize]{caption}
\usepackage[linesnumbered,ruled,vlined]{algorithm2e}
\usepackage{array}
\usepackage{float}
\usepackage{comment}
\usepackage{colortbl}
\usepackage{etoolbox}
 \newcommand{\MyWidth}{1.1}
 \newcommand{\MyColumn}{0.49}

 \renewcommand\IEEEkeywordsname{Keywords} % for IEEE keywords
\usepackage{orcidlink}
\hypersetup{hidelinks}

\title{Optimizing in the Cloud Compression of Files}

\author{
\IEEEauthorblockN{Pinki Pinki\,\orcidlink{0000-0001-8388-4216}}
\IEEEauthorblockA{BITS Pilani Goa, India\\
456pinkiyadav@gmail.com}
\and
\IEEEauthorblockN{Manthan Kuber}
\IEEEauthorblockA{BITS Pilani Goa, India\\
h20230031@goa.bits-pilani.ac.in}
\and
\IEEEauthorblockN{Omkar Patil}
\IEEEauthorblockA{BITS Pilani Goa, India\\
h20230041@goa.bits-pilani.ac.in}
\and
\IEEEauthorblockN{Arnab K. Paul}
\IEEEauthorblockA{BITS Pilani Goa, India\\
arnabp@goa.bits-pilani.ac.in}
\and
\IEEEauthorblockN{Vinayak Naik\,\orcidlink{0000-0003-3637-2167}}
\IEEEauthorblockA{BITS Pilani Goa, India\\
vinayak@goa.bits-pilani.ac.in}
}

\begin{document}
\maketitle
\label{sec:abstract}
\maketitle

\begin{abstract}
In the era of cloud computing, efficient file compression is essential for optimizing storage space, reducing latency, and improving cost efficiency. Managing and optimizing cloud resources through effective compression techniques is crucial with the ever-growing volumes of data being generated and stored in the cloud. This study aims to optimize the data compression process by balancing the compression ratio, compression time, and associated costs, considering various compression levels and types of Amazon EC2 instances. The higher the compression ratio, the smaller the compressed data size compared to the uncompressed one. The lower the compression time, the lesser the delay. The lower the cost, the better the savings. Through an exhaustive analysis of files of different sizes and extensions, we present a comprehensive trade-off between compression levels, latency, and EC2 instances. We identify a \enquote{golden mean} regarding the compression level and the selection of the EC2 instance, achieving an optimal balance between the compression ratio, time, and cost. This golden mean is the key for efficient compression processes, optimizing storage, latency, and cost. Our findings emphasize the importance of selecting the appropriate compression level and instance type to minimize cost, reduce compression time, and maximize the compression ratio.
\end{abstract}


\section{Introduction}
\label{sec:intro}
In today's digital era, the rapid creation, sharing, and storage of data have reached unprecedented levels. This explosion of data has made data compression essential and critical for managing the sheer volume efficiently. Compressing data reduces its size, making it more manageable and cost-effective to store, transmit, and process. 
This is particularly crucial given the exponential growth of data worldwide.
The cost of storing large volumes of data can be prohibitive, particularly in cloud storage or archival systems.Data compression addresses this challenge by reducing the storage footprint through smaller file sizes. 
This not only lowers storage costs, but also improves overall efficiency, especially for organizations dealing with large amounts of data over extended periods. Additionally, data compression leads to faster data transmission speeds as smaller files require less time to transfer over networks. 
This speed advantage is beneficial for various scenarios, such as downloading files, transferring data between Clouds, or accessing remote resources, where time is of the essence.
Compressed data improves user experience by improving the loading times of web pages, multimedia content, and other digital resources. Reducing latency and wait times significantly contributes to a smoother and more enjoyable user interaction.

In cloud computing, compressing data in the cloud offers several advantages over on-premise compression. 
%Cloud platforms provide scalability, cost-effectiveness, accessibility, redundancy, disaster recovery mechanisms, integration with cloud services, automation, management features, and a global reach, all of which contribute to a more flexible, efficient, and robust data management ecosystem. Overall, data compression, especially when leveraged in the cloud, is essential for addressing the challenges posed by the rapid growth of data and the need for efficient data management and transmission in today's interconnected world.
% \input{motivation}

\section{Background}
\label{sec:background}
% \subsection{Background}

This section delves into the fundamental concepts of data compression and Zstandard, an algorithm for fast compression that significantly reduces data size.

\subsection{Data Compression}
 
 %\noindent\textbf{Background}
Data compression~\cite{sayood2017introduction, shirani2008data} plays a vital role in modern computing and telecommunications, especially with the explosive growth of digital data. As the demand for efficient storage, transmission, and processing of large volumes of information increases, data compression reduces data size, making it more manageable and cost-effective. At its core, data compression reduces the number of bits needed to represent data, resulting in benefits like saved storage capacity, faster file transfers, and reduced costs for storage hardware and network bandwidth. Compression algorithms focus on eliminating redundant data or repeating information to achieve these efficiencies.

The compression algorithms fall into two main categories- Lossless and Lossy Compression. Lossless Compression ensures that all original data is preserved, while Lossy Compression sacrifices some data accuracy for higher compression ratios.
\subsection{Zstandard Compression Algorithm}

Zstandard is a lossless compression algorithm developed by Yann Collet at Facebook (Meta). \textit{zstd}~\cite{collet2016zstandard} is the corresponding reference implementation in C, released as open-source software in 2016.
Zstandard combines recent compression breakthroughs, like Finite State Entropy, with a performance-first design and then optimizes the implementation for the unique properties of modern CPUs.%for shortening
As a result, it improves upon the trade-offs made by other compression algorithms and has a wide range of applicability with very high decompression speed.
\textit{zstd} uses a dictionary to store data patterns that occur frequently. \textit{zstd} analyzes the input data to identify its characteristics, such as the type of data, its structure, and the frequency of patterns. The best strategy to achieve the highest compression is selected based on these characteristics ~\cite{collet2016zstandard}.
It can use multiple threads to compress or decompress data in parallel, significantly improving speeds on systems with multiple CPU cores. It divides the input data into smaller blocks and compresses each block individually. This allows for faster compression and decompression speeds and better memory efficiency, especially for large datasets. 
\textit{zstd} offers different compression levels that can be used to balance compression ratio and compression and decompression speed. %These levels range from 1 to 22. 
Levels 1-9 are the fastest compression levels suitable for applications prioritizing speed over compression ratio. Levels 11 to 22 offer the highest compression ratios but are the slowest.

They are ideal for applications that require the highest possible compression. It offers various modes to optimize the performance per the user's needs by choosing the optimal levels among the available ones. 
Ultra mode unlocks high compression levels beyond 20 (maximum 22), using much more memory.     
Adapt mode is the latest feature for automatic level determination for large data streams. Adaptive mode measures the speed of the input and output files, or pipes, and adjusts the compression level to match the bottleneck.

\begin{table}[h!]
\begin{center}
\begin{tabular}{|l|c|c|c|}
\hline
\textbf{Algorithm} & \textbf{trivial data} & \textbf{random data} & \textbf{wav data} \\
\hline
LZMA & 160 Mbps & 16 Mbps & 8 Mbps \\
\textit{zstd} & 4000 Mbps & 2000 Mbps & 560 Mbps \\
\textit{zlib} & 320 Mbps & 104 Mbps & 48 Mbps \\ \hline
\end{tabular}
\vspace{0.5em}
\caption{Compression speeds of different algorithms for trivial, random, and wav data. There is performance degradation in LZMA compared to \textit{zstd} and zlib.}
\label{speeds}
\end{center}
\end{table}
% \endgroup
LZMA has the problem of slowing down a lot on incompressible data and can even choke pretty badly on compressible data, which Zstandard does not do nearly as much. This means Zstandard can be used indiscriminately, while LZMA frequently needs some qualifier to avoid processing incompressible data and the associated performance loss.
To quantify this difference in performance, consider the compression speeds for trivial, random, and wav data as shown in Table \ref{speeds}. 
Trivial data refers to highly compressible data, such as files filled with repetitive patterns. In contrast, random data lacks any noticeable patterns or redundancy, making it inherently challenging to compress. A wav data, an audio format, falls between these extremes; while not entirely non-compressible, it contains a significant amount of high-entropy data, posing challenges for certain compression algorithms. \textit{zstd} has the maximum speed for all types.

\begin{table}[h!]
\centering
\begin{tabular}{|l|c|c|c|}
\hline
\textbf{Library} & \textbf{Compression} & \textbf{Compression} & \textbf{Decompression} \\
 & \textbf{Ratio} & (Mbps) & (Mbps) \\
\hline
\textit{zstd} & 2.887 & 4080  & 12640  \\
\hline
%\textit{zstd} 1.5.6 --fast=1 & 2.437 & 4360  & 15120  \\
%\hline
%\textit{zstd} 1.5.6 --fast=3 & 2.239 & 5200  & 16000  \\
%\hline
\textit{zlib} & 2.743 & 760  & 3200  \\
\hline
\textit{brotli} & 2.702 & 3160  & 3440  \\
\hline
\textit{quicklz} & 2.238 & 4200  & 6000  \\
\hline
\textit{lzo1x} & 2.106 & 5200  & 6600  \\
\hline
\textit{lz4} & 2.101 & 5600  & 32000  \\
\hline
\textit{lzf} & 2.077 & 3360  & 6640  \\
\hline
\textit{snappy} & 2.073 & 4240  & 13280  \\
\hline
\end{tabular}
\caption{A comparison of the libraries. \textit{zstd} is recommended for its excellent balance of high compression and decompression speeds, along with a good compression ratio.}
\label{fig:zstd}
\end{table}

The data in Table~\ref{fig:zstd} reflect the results of testing and comparing various fast compression libraries on a desktop equipped with a Core i7-9700K CPU running at 4.9GHz and running Ubuntu 20.04 (Linux kernel version 5.15.0-101-generic). These tests are conducted using \textit{lzbench}, an open-source in-memory benchmark tool~\cite{inikep} and compiled with \textit{gcc} 9.4.0. The benchmark was performed on the Silesia compression corpus, a standard dataset for evaluating compression algorithms.

\section{Related Work}

We divide the existing work into two categories - Cloud optimization and Compression techniques. 

 Cloud optimization enhances efficiency, performance, and cost-effectiveness through data deduplication, tiered storage, load balancing, CDNs, dynamic voltage scaling, geographic data center optimization, resource allocation, cost management, and continuous monitoring. 
Compression techniques, both Lossless and Lossy, such as Huffman coding and DCT, enhance data handling and storage efficiency. Recent advancements include machine learning-based and adaptive compression methods. We review significant studies and developments in these areas.

 \subsection{Cloud Optimization}
 
%%%%%%%%%%%%%%%%%%%%%%%%%%%
% Previous studies have examined cloud compression from storage, networking, energy, and data-center selection perspectives. Nicolae~\cite{nicolae2010high} demonstrated the advantages of adaptive and dynamic compression in large-scale data applications using BlobSeer, achieving high throughput while reducing storage and bandwidth usage with limited access overhead on the Grid'5000 testbed. Nguyen and Le~\cite{nguyen2019joint} jointly optimized data movement between fog and cloud servers that jointly addressed compression, offloading, and resource allocation. Al-Kadhim~\cite{al2021energy} focused optimizing energy efficiency and network lifetime in IoT-Cloud systems by reducing power consumption during compression and transmission to extend the network lifetime. Abdullah~\cite{abdullah2019data} proposed heuristic algorithms—Simple Greedy, Partly Compressed and Fully Compressed-for cost-efficient cloud data center selection. The Fully Compressed algorithm minimized cost but increased latency and showed that partial compression balances cost and latency. Our work emphasized the performance evaluation tests of zstd over different file types, file sizes, compression levels, and EC2 instances to comprehensively understand compression ratio, compression time, and cost.
%%%%%%%%%%%%%%%%%%%%%

%%%%%%%%%%%%%%%%%

Cloud optimization uses various strategies to improve the efficiency and performance of cloud environments, focusing on storage, networking, power management, and data center selection.

\noindent \textbf{Storage} 
In 2010, Nicolae~\cite{nicolae2010high} examined the advantages of transparent data compression in large-scale data-intensive applications using adaptive compression within the BlobSeer storage service. 
The study on the Grid'5000 testbed demonstrated high throughput and significant storage and bandwidth savings under heavy concurrency, although it did not focus on cloud cost optimization. Future works explored adaptability for multimedia data and dynamic chunk sizes.

In 2011, Nicolae~\cite{nicolae2011benefits} presented a study on integrating a dynamic compression approach with BlobSeer for cloud data storage. The results showed notable reductions in storage space and bandwidth usage with minimal effects on data access performance. 
The work presented by Nicolae primarily addresses throughput, storage, and bandwidth efficiency in adaptive compression within a storage service. In contrast, our study aims to optimize compression time, ratio, and cost across various instance types and compression levels in the cloud environment using \emph{zstd}.

\noindent \textbf{Network}
In 2019, Nguyen and Le~\cite{nguyen2019joint} tackled the optimization of data movement between fog and cloud servers by transforming a complex problem into a Mixed Integer Nonlinear Programming (MINLP) problem. It focused on joint data compression, offloading decisions, and resource allocation to improve system performance while meeting quality-of-service requirements. 
The work focused on optimizing data movement and resource allocation in a Fog-Cloud environment to enhance system performance. In contrast, our study focuses on balancing compression time, compression ratio, and cost between different instance types and compression levels.

\noindent \textbf{Power}
In 2021, Al-Kadhim~\cite{al2021energy} proposed optimizing energy efficiency and network lifetime in IoT-Cloud systems by minimizing power consumption during data compression and transmission. The study aims to keep the battery levels of the IoT device above a certain threshold to extend the service life of the network. It evaluated various compression schemes to reduce data traffic and energy use in smart building environments.
This study is different from our problem statement, which emphasizes balancing compression time, cost, and ratio across different instance types and compression levels without the specific focus on IoT-Cloud systems and energy efficiency.

\noindent \textbf{Proximity of Cloud}
In 2019, Abdullah~\cite{abdullah2019data} explored heuristic algorithms for optimal data center selection in Cloud storage to minimize costs and meet SLA requirements in his thesis. The study introduced three algorithms -- Simple Greedy, Partly Compressed, and Fully Compressed. The simulation results indicated that the Fully Compressed algorithm offered the lowest cost but resulted in the highest data access latency, whereas the Partly Compressed algorithm balances cost and latency. The Simple Greedy algorithm, although more costly, achieves the lowest latency. The research provided insights into the trade-offs between cost and performance in Cloud storage optimization.
Abdullah's research provided insights into the trade-offs between cost and performance in Cloud storage optimization. This differs from our problem statement, which focuses on balancing compression time, ratio, and cost between different instance types and compression levels.

\subsection{Compression Algorithms}
Compression techniques improve data handling and storage efficiency. They include both Lossless and Lossy methods, and recent advancements have introduced innovative approaches to tackle the increasing complexity and volume of data.

In 2015, Kaur \textit{et al.}~\cite{kaur2015review} addressed the storage challenges in Cloud computing resulting from the rapid growth in data complexity. Their work explored compression techniques, including Lossy, Lossless, and Adaptive Huffman coding, and presented a new genetic compression method designed to efficiently handle large volumes of multimedia data. The study emphasized the need for innovative approaches to reduce storage space and bandwidth usage, particularly for multimedia applications. It highlighted the significant role of Lossy compression in optimizing Cloud storage and reducing deployment costs.

In 2021, Bai \textit{et al.}~\cite{bai2021joint} introduced the JCDEA algorithm for joint optimization in Fog computing, analyzing the impacts of data compression, energy harvesting, and different application scenarios. The study found that Fog computing typically had lower costs than local and Cloud computing, with the Cloud providing additional support in more complex settings. Factors affecting system costs included the compression ratio, types of user devices, and the amount of data offloaded. The research showed that the JCDEA algorithm outperformed random selection methods and highlighted the importance of addressing latency-sensitive, energy-sensitive, and general scenarios to achieve optimal performance in Fog computing.

Recent work in compression has focused on structure-aware frameworks that exploit data semantics. In 2025, Collet \textit{et al.}~\cite{collet2025openzl} propose OpenZL, which is a graph-based model with composable codecs to exploit structural characteristics of the data. In 2026, Patsakis \textit{et al.}~\cite{patsakis2026nyx} used this approach with format-aware preprocessing and learned strategies to improve performance on structured data.  These approaches rely on schema-aware transformations, which are less efficient with heterogeneous, unstructured or weakly structured data, especially when the underlying structure is explicitly exploited.
In contrast, our work focuses on general-purpose compression using Zstandard across diverse real-world file types (pdf, doc, ppt, xls, and xml) in cloud environments. We systematically analyze the trade-offs between compression ratio, compression time, and cost across multiple EC2 instance types and compression levels to identify practical and efficient compression strategies.

\section{Problem Statement and Dataset}
\label{sec: problem statement}

We define the problem statement and provide details of the dataset chosen to collect metrics.

\subsection{Problem Statement}

This study aims to optimize the data compression process in the cloud environment, addressing a multi-objective problem of balancing compression time, compression ratio, and associated costs while considering various compression levels and compute instances. The goal is to determine the most efficient strategy that minimizes compression time and cost while maximizing the compression ratio. This involves considering trade-offs between speed, resource utilization, and economic factors across different instance types and compression levels.
The compression ratio, a vital metric in data compression, is determined by dividing the uncompressed data size by the compressed data size.

Lossless compression is used for this study since we target archival file storage, which is typically used in industries.
For our work, we select the following three metrics to evaluate an approach to data compression in the cloud.

\noindent \textbf{Compression Ratio} It is determined by dividing the uncompressed data size by the compressed data size. Mathematically, it is expressed as follows.
\[ 
\text{Compression Ratio} = \frac{\text{Uncompressed Size}}{\text{Compressed Size}}
\]
\noindent \textbf{Compression Time} It is the time taken to compress a file, directly affecting latency and performance. If \( t_{\text{start}} \) is the time that compression starts and \( t_{\text{end}} \) is the time at which compression ends, it can be expressed as follows.
\[
\text{Compression Time} = t_{\text{end}} - t_{\text{start}}
\]
\noindent \textbf{Compression Cost} It is the expense incurred in utilizing computational resources for the compression process. The choice of EC2 instance types typically influences the cost. If \( C_{\text{rate}} \) is the cost rate per unit time for an EC2 instance, the Compression Cost can be expressed as:
\[
\text{Compression Cost} = C_{\text{rate}} \times \text{Compression Time}
\]
We select various compute instances, general purpose, compute-optimized, and memory-optimized, to determine which works best from the perspectives of the compression ratio, time, and cost.
Our research aims to identify the optimal compute instance type for data compression, considering the performance of these instances across various compression levels and file types. By evaluating these factors, we seek to provide information on selecting the most suitable instance type that optimizes the compression ratio, the compression time, and the cost while maximizing efficiency.

\subsection{Dataset}
\begin{figure}[h!]
\centering
\includegraphics[width=0.45\textwidth]{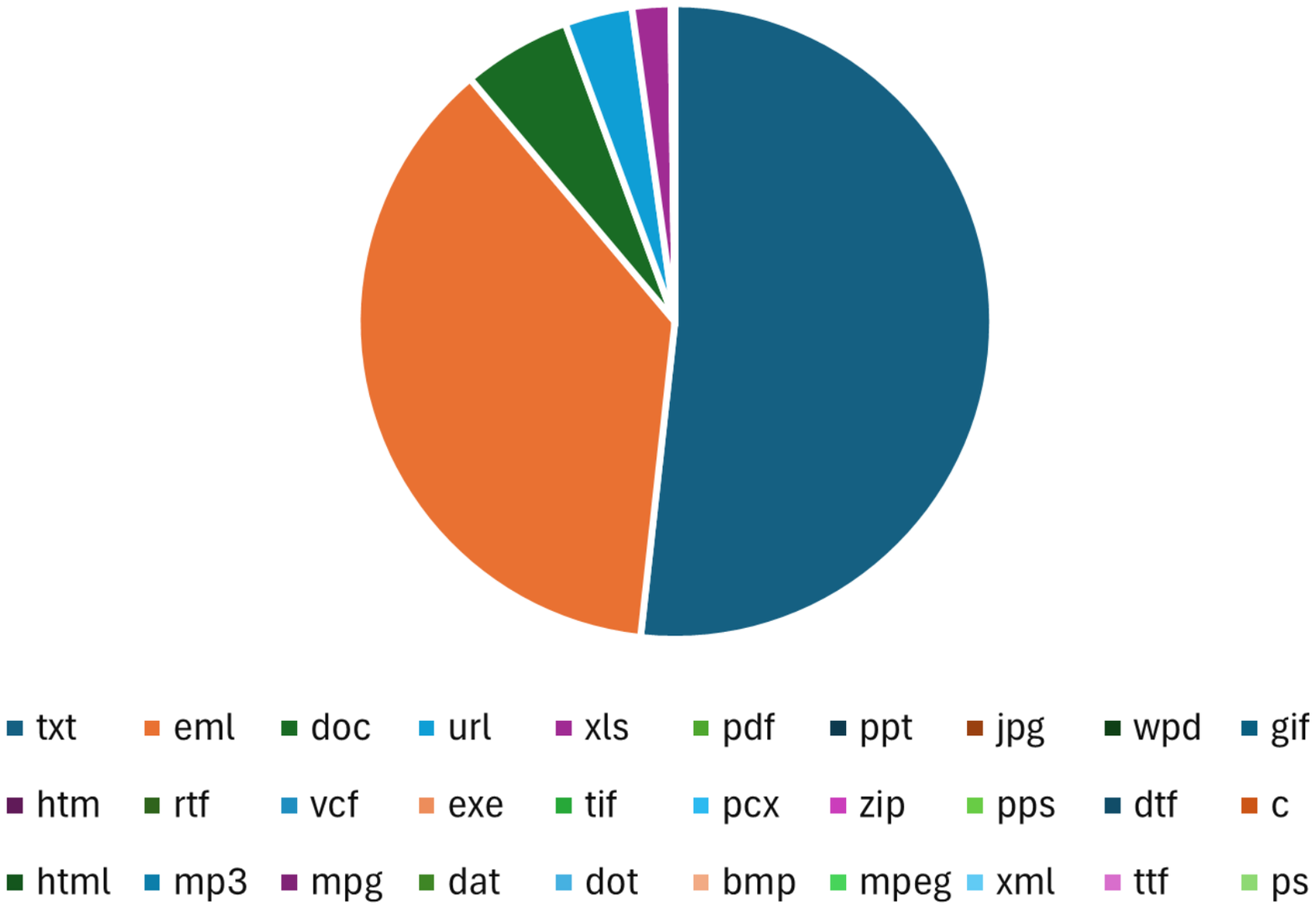}
% \includegraphics[width=0.75\textwidth]{Dataset.pdf}
% \vspace{-0.6cm}
      \caption{The detailed contribution of the top-30 file extensions in the dataset by count.}
  \label{fig:dataset}
\end{figure}

The EDRM Enron Email dataset~\cite{edrm_enron} is an extensive collection of emails and attachments that were exchanged between Enron Corporation employees. This now-defunct energy company was based in Houston, Texas.
The dataset is named after the Electronic Discovery Reference Model (EDRM), a framework for managing electronic data during legal discovery. The dataset is 176 GB large and comprises files of 201 unique file extensions. The details of the data set are shown in Table \ref{tab:table1} and Figure~\ref{fig:dataset}. 

% \begingroup
% \setlength{\abovecaptionskip}{0pt}
% \setlength{\belowcaptionskip}{0pt}
% % \setlength{\intextsep}{0pt}
% \setlength{\textfloatsep}{0pt}
% \setlength{\floatsep}{0pt}

\begin{table}[h]
\centering
\resizebox{\columnwidth}{!}{%
\begin{tabular}{|c|c|c|c|}
\hline
\textbf{Extensions} & \textbf{Count} & \textbf{Mean size of files} & \textbf{Max size of files} \\ 
 &  & (KB) & (MB) \\
\hline
txt        & 1,721,672      & 6.42                      & 26.84                    \\ \hline
eml        & 1,234,387      & 76.69                      & 172.20                   \\ \hline
doc        & 184,174       & 90.28                     & 9.57                    \\ \hline
url        & 1,15,317       & 0.0882                     & 2.125                     \\ \hline
xls        & 67,176         & 288.06                    & 38.58                     \\ \hline
pdf        & 22,935       & 253.39                      & 10.98                       \\ \hline
ppt        & 19,457       & 807.01                      & 15.19                       \\ \hline
xml        & 270       & 8863.9                      & 25.84      \\ \hline             
               
\end{tabular}%
 }
% \vspace{0.5cm}
\caption{Statistics of the top file extensions in the dataset, including the number of files, mean size, and maximum file size.}
\label{tab:table1}
\end{table}
% \endgroup
\section{Implementation}
\label{sec:implement}

We justify the selection of our Cloud service provider and mention the choices available for computation within the selected provider.

\subsection{Selection of Cloud Provider}

We select Amazon Web Services (AWS) as the platform because its established infrastructure offers more than 200 services, including innovative billing models such as pay-per-minute. 
%%%%%%%%%This platform provides scalability, backup services, and an on-demand pricing model, enabling users to pay only for the services they use without complex contracts. 
Amazon EC2 (Elastic Compute Cloud) is notable for its scalable computing power, remote application management, and efficient resource utilization among the best AWS services. 
Amazon S3 (Simple Storage Service) is an object storage service that offers industry-leading scalability, data availability, security, and performance. It allows customers of all sizes and industries to store and protect any amount of data for various use cases, such as data lakes, websites, mobile applications, backup and restore, archive, enterprise applications, IoT devices, and big data analytics.

% \begin{figure}[t]
% \centering
% % \includegraphics[width=0.4\textwidth]{imgs/aws instance types.png}
% \includegraphics[width=0.4\textwidth]{aws-instance types.pdf}
%       \caption{Types of EC2 instances.}
%   \label{fig:aws}
% \end{figure}

In the rapid revolution of Cloud computing, AWS facilitates various services that cater to various fields and needs. The following are the top AWS services that are widely used.

\begin{enumerate}
    \item Amazon EC2
    \begin{itemize}
        \item Provides scalable computing power via the Cloud.
        \item Allows users to run applications and manage workloads remotely.
    \end{itemize}
    
    \item Amazon S3 
    \begin{itemize}
        \item Offers scalable object Storage as a Service.
        \item Provides high durability for storing and retrieving any amount of data.
    \end{itemize}

    % \item AWS Lambda
    % \begin{itemize}
    %     \item A service in Serverless Architecture with Function as a Service (FaaS).
    %     \item Facilitates serverless computing by running code in response to events.
    %     \item Automatically manages the background environment of servers.
    %     \item Allows developers to focus solely on the logic of code building.
    % \end{itemize}
    
    % \item Amazon RDS (Relational Database Service)
    % \begin{itemize}
    %     \item Simplifies the management of databases.
    %     \item Provides highly available relational databases in the cloud.
    % \end{itemize}
    
    % \item Amazon VPC (Virtual Private Cloud)
    % \begin{itemize}
    %     \item Enables users to create isolated networks within AWS.
    %     \item Provides options for public and private exposure.
    %     \item Offers safe and adaptable configurations of resources.
    % \end{itemize}
\end{enumerate}

We choose AWS EC2 Service because
Amazon EC2 service within Amazon Web Services (AWS) Cloud provides scalable computing capacity. Utilizing Amazon EC2 helps reduce hardware expenses, enabling quicker application development and deployment.

\subsection{Selection of Compute Instances}
A wide variety of EC2 instance types are available, each optimized for specific use cases and resource configurations.
Instance types comprise varying combinations of CPU, memory, storage, and networking capacity, allowing users to choose the appropriate mix of resources for their applications.
\begin{itemize}[label=\textbullet]
    \item General Purpose (M and T)
    \item Compute Optimized (C)
    \item Memory-Optimized (R, X, and Z)
    \item Storage Optimized (I, D, and H)
    \item Accelerated Computing (P, G, and F)
\end{itemize}
We select EC2 instances from the C, M, and T families as these are the most commonly used, specifically, c5.2xl, c5.xl, m5.xl, t3.xl, and t2.xl. Each offers unique combinations of vCPUs, memory, and performance characteristics; refer to  Table \ref{tab:table2}. These configurations are crucial in determining the most efficient data compression strategy considering computing power, memory utilization, and cost-effectiveness.
We did not choose Memory-Optimized, Storage Optimized, or Accelerated Computing EC2 Instances, as data compression and storage workloads typically do not require high memory, storage capacity, or specialized computing capabilities. 
The five EC2 instances that meet our needs effectively and are most commonly used are as follows:

\begin{enumerate}
    \item \textbf{c5.2xl} It is optimized for compute-intensive workloads and delivers cost-effective high performance at a low price-per-compute ratio. However, their limited memory could reduce efficiency in memory-intensive applications. The c5.2xl instance is in the compute optimized family with 8 vCPUs, 16.0 GiB of memory and up to 10 Gibps of bandwidth starting at \$0.34 per hour.
    
    \item \textbf{c5.xl} It is optimized for compute-intensive workloads and delivers cost-effective high performance at a low price-per-compute ratio. The c5.xl instance is in the compute optimized family with 4 vCPUs, 8.0 GiB of memory and up to 10 Gibps of bandwidth starting at \$0.17 per hour. Similar to c5.2xl, the limited memory could impact performance in memory-demanding applications.

    \item \textbf{m5.xl} It provides a balance of compute, memory, and network resources and can be used for various  workloads. This instance type is ideal for applications that use these resources equally, such as web servers and code repositories. 
    It provides consistent and predictable performance, but it may not be ideal for workloads with high computing power or memory.
   \item \textbf{t3.xl} It is next-generation burstable general-purpose instances that provide a baseline CPU performance with the ability to burst as needed. They offer a balance of compute, memory, and network resources, ideal for applications with moderate CPU usage that experience temporary usage spikes. However, sustained high CPU usage could lead to throttling, potentially affecting performance in the long run.
    \item \textbf{t2.xl} It provides a baseline level of CPU performance that can burst above the baseline. T2 unlimited instances can sustain high CPU performance as long as the workload needs it. A sustained high CPU usage can lead to additional costs in T2 Unlimited mode, reducing cost effectiveness.
    
\end{enumerate}

\begin{figure}[h!]
\centering
\includegraphics[width=0.4\textwidth]{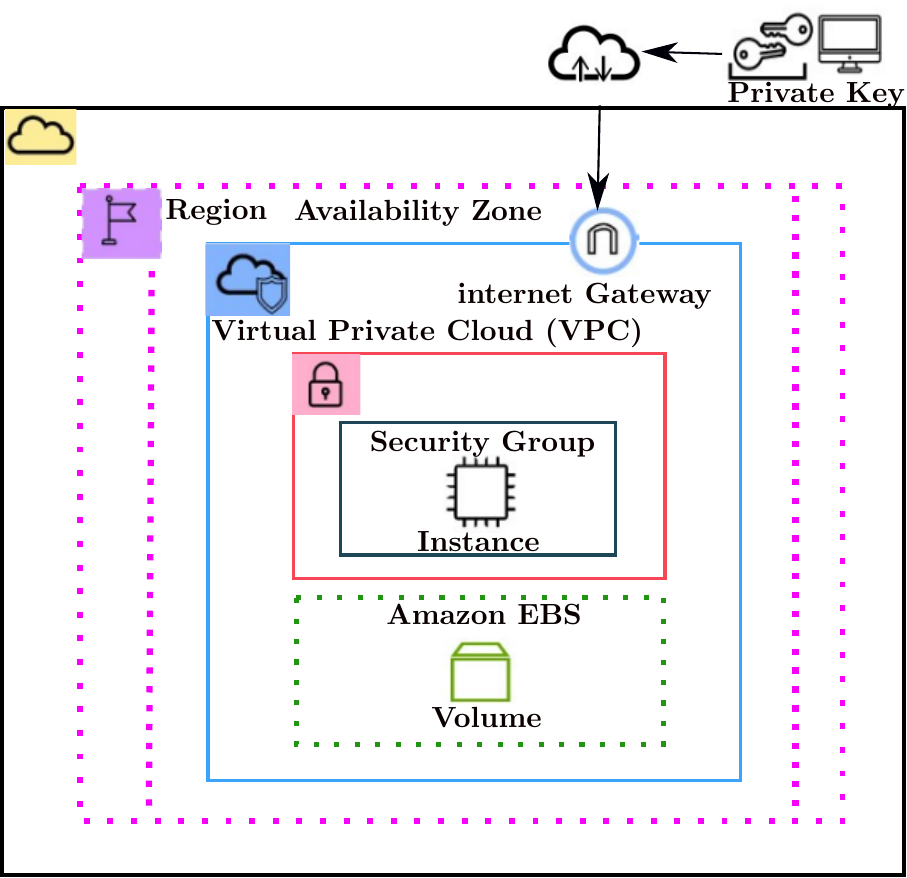}
      \caption{Implementation setup to measure the performance of compression in AWS.}
  \label{fig: EC2}
\end{figure}
\subsection{Execution}
We outline the implementation setup, which focuses on automating the deployment of EC2 instances, S3 buckets, and the necessary roles and security services, as shown in Figure~\ref{fig: EC2}.
We use S3 to store raw data. This automation was realized using Python scripts that leverage libraries such as \textit{zstd} for compression and \textit{psutil} for system monitoring and management tasks. %%\textit{psutil}, being a robust Python library, offers functionalities to handle system-level information. 
Our Python scripts are designed to store compression-related data and system performance metrics in CSV files, facilitating streamlined analysis in subsequent stages. We select various file types to evaluate compression efficiency in various file formats: doc, pdf, ppt, xls, and xml. For each file type, we generated tar files of different sizes, 50 MB, 100 MB, 250 MB, and 500 MB, to observe the impact of file size on compression results.

Using the capabilities of \textit{zstd}, compression experiments are conducted across all twenty-two compression levels. These experiments are executed on different EC2 instances to ensure a complete evaluation. The resulting data are recorded, including compression ratios and system metrics. This systematic approach allows for detailed analysis and the gathering of information on compression efficacy under various conditions.
\begin{table}[h!]
\centering
\begin{tabular}{|c|c|c|c|c|}
\hline
\textbf{Instance} & \textbf{Family} & \textbf{vCPU} & \textbf{Memory} & \textbf{Pricing} \\ 
                  &                  &               &                  (GB)    &  (\$/hr) \\ \hline
c5.2xl & C5              & 8             & 16                    & 0.34           \\ \hline
c5.xl & C5              & 4             & 8                    & 0.17           \\ \hline
m5.xl  & M5              & 4             & 16                    & 0.192         \\ \hline
t2.xl  & T2              & 4             & 16                    & 0.1856         \\ \hline
t3.xl  & T3              & 4             & 16                    & 0.1664         \\ \hline
\end{tabular}
% \vspace{0.5cm}
\caption{Specifications and pricing of EC2 instances.}
\label{tab:table2}
\end{table}
\label{sec:eval}

\section{Evaluation}
This section compares the interplay of compression level with compression ratio, compression time, and EC2 instances. The compression time and choice of the EC2 instance impact execution cost.

The experiments involve (a) different file types doc, pdf, ppt, xls, and xml, (b) different sizes 50 MB, 100 MB, 250 MB, and 500 MB, (c) different EC2 instances c5.2xl, c5.xl, m5.xl, t2.xl and t3.xl, and (d) with different compression levels. The following experiments are performed on the EDRM dataset. The specifications of the EC2 instances are shown in Table~\ref{tab:table2}. 
 %We systematically collect the metrics after completing compression experiments on all three instances for all file types of four different sizes and all ten compression levels. 
We analyze the performance of different file sizes (50 MB, 100 MB, 250 MB, and 500 MB) for doc, pdf, ppt, xml, and xls files in various EC2 instances. The analysis focuses on two key metrics: the variation of compression time and compression ratio with compression level for different file sizes. The experiments showing results in different EC2 instances are as follows.
\begin{enumerate}
    \item \textbf{EC2 instance c5.2xl}
    % In this experiment, we showcase the performance analysis of different file sizes (50 MB, 100 MB, 250 MB, and 500 MB) for doc, pdf, ppt, xml, and xls files using an EC2 instance c5.2xl. Figures~\ref{eval:exp1a} and ~\ref{eval:exp1d}
    % % ,~\ref{eval:exp1c},~\ref{eval:exp1d} 
    % illustrate two key metrics: compression level with time and compression level with compression ratio for file sizes of 50 MB
    % % , 100MB, 250MB, 
    % and 500 MB. 

   In Figures~\ref{eval:exp1a} and ~\ref{eval:exp1d}, we observe that the lowest compression ratio is at level 3, while the highest is achieved at level 22. Among all file types, pdf and ppt show the lowest compression ratio, followed by doc, xls, and xml, which show the highest compression ratio. 
   The compression ratio for pdf files ranges from 1.256 to 1.8475, while for ppt files, it ranges from 1.2778 to 2.1059. For the doc files, it ranges between 3.40 and 5.528; for xls files, from 5.96 to 9.78; and for xml files, it shows the widest range from 10.59 to 16.414. Across compression levels, there is minimal variation in ratios from levels 3 to 15, with levels 9, 11, 13, and 15 showing nearly identical ratios. The noticeable increases are observed at levels 17 and 19, and a significant jump at level 22, particularly for xml files.
   Compression times increase gradually from level 3 to level 22, with level 22 requiring the maximum time for compression. Levels 9, 11, 13, and 15 show minimal differences in compression times, but there is a notable increase at higher levels.
    The pdf and ppt files consistently have minimal compression times across all levels, whereas xml files take the maximum time to compress at higher levels, followed by xls. %In contrast, doc files have moderate compression times. 
    50 MB tarballs compress faster than 500 MB tarballs for all file types. Levels 3 to 15 exhibit similar compression times across different file types, while differences become apparent at levels 17, 19, and 22. At level 22, xml files take around 70 minutes to compress 500 MB tarballs, the maximum among all file types, whereas PDF files take approximately 11 minutes, the minimum time recorded.

    \begin{figure}[h!]
\centering
    \begin{subfigure}[b]{\MyColumn\columnwidth}
        \includegraphics[width=\MyWidth\linewidth]{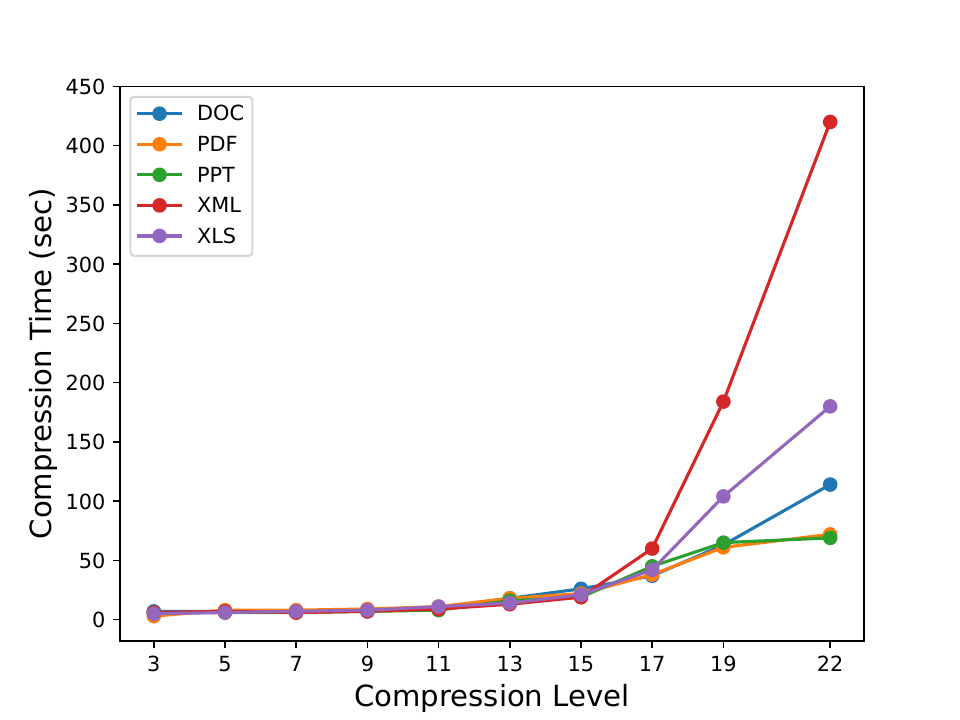}
        \subcaption{Compression Time}
    \end{subfigure}
    \hfill
\begin{subfigure}[b]{\MyColumn\columnwidth}
        \includegraphics[width=\MyWidth\linewidth]{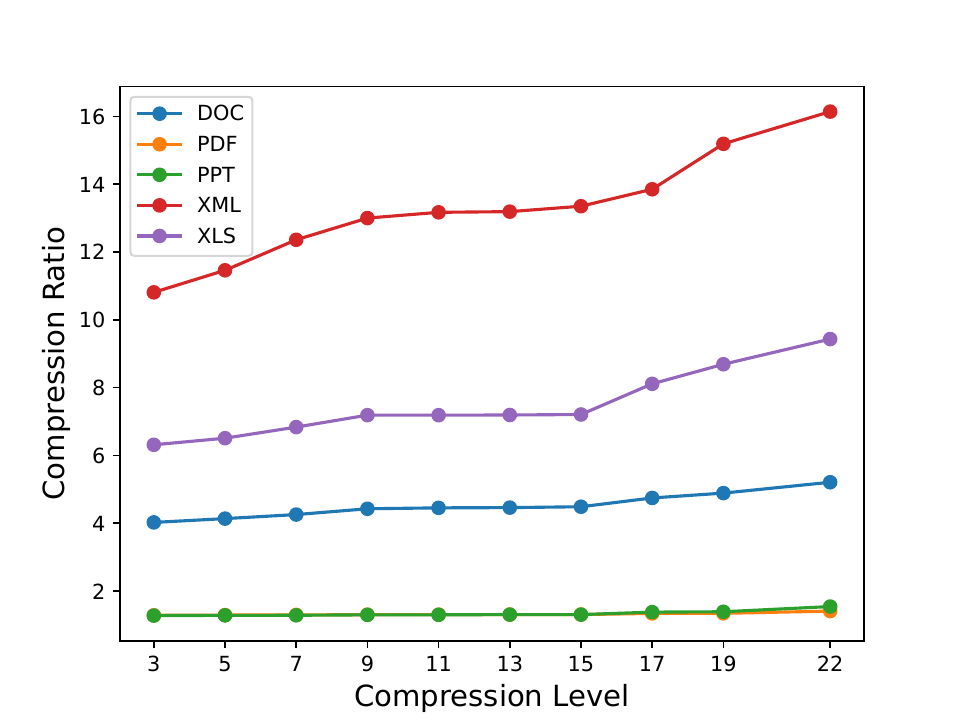}
        \subcaption{Compression Ratio}
    \end{subfigure}
    % \begin{subfigure}{0.3\textwidth}
    %     \includegraphics[width=\textwidth]{plots/exp1/Figure_3_50MBf.png}
    %     \subcaption{Compression level vs CPU Usage.}
    % \end{subfigure}
    \caption{Performance of 50 MB tar files of doc, pdf, ppt, xml, and xls with EC2 instance c5.2xl.}
     \label{eval:exp1a}
  \end{figure}

   \begin{figure}[h!]
\centering
    \begin{subfigure}[b]{\MyColumn\columnwidth}
        \includegraphics[width=\MyWidth\linewidth]{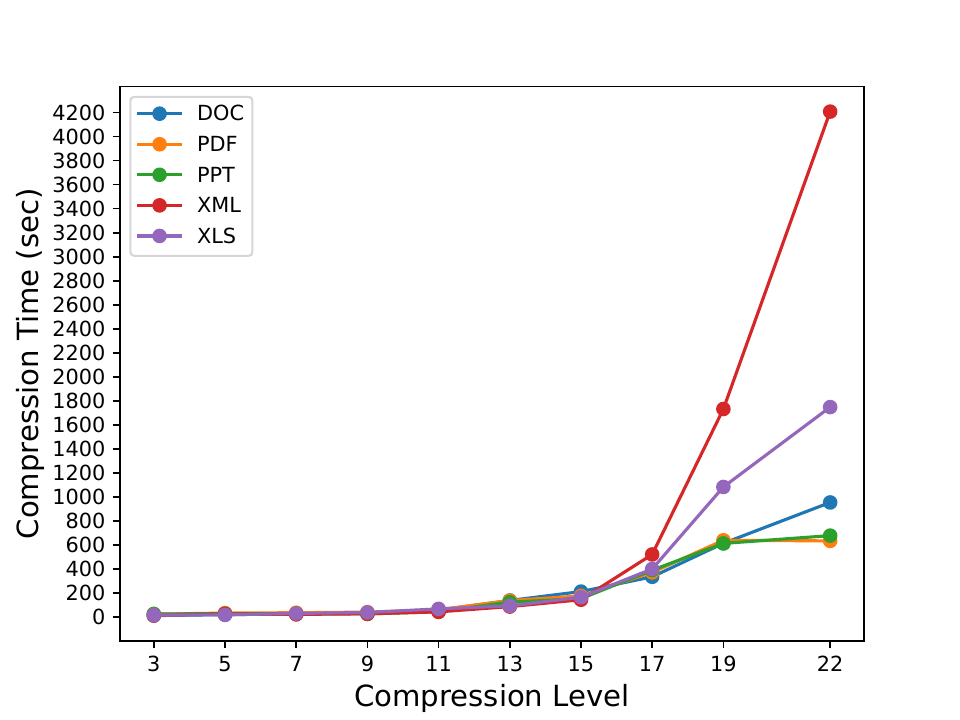}
        \subcaption{Compression Time}
    \end{subfigure}
\begin{subfigure}[b]{\MyColumn\columnwidth}
        \includegraphics[width=\MyWidth\linewidth]{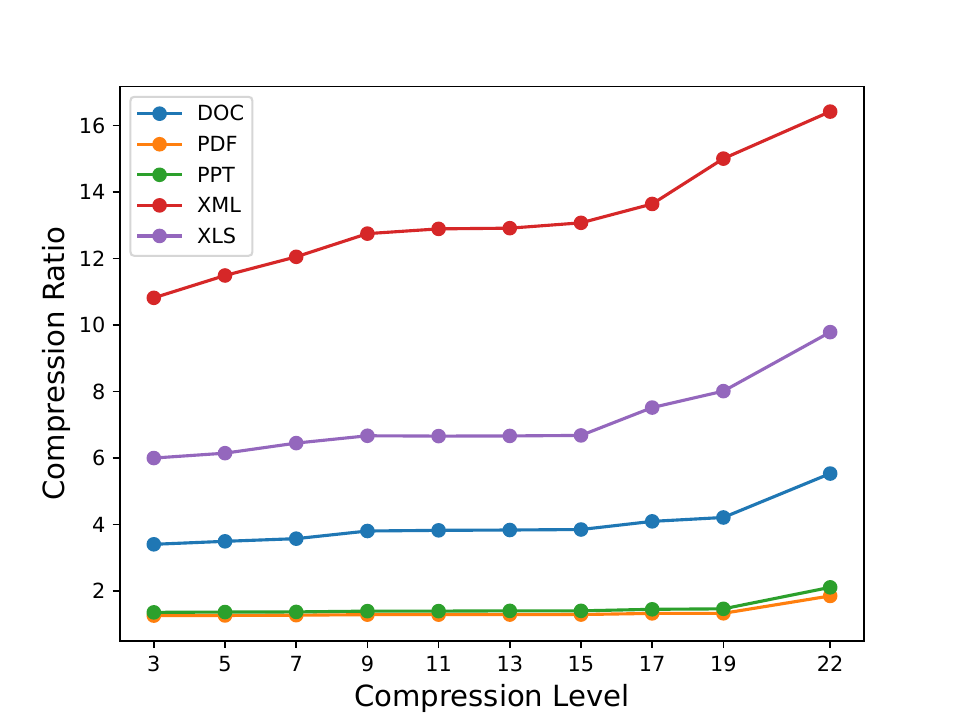}
        \subcaption{Compression Ratio}
    \end{subfigure}
    % \begin{subfigure}{0.235\textwidth}
    %     \includegraphics[width=\textwidth]{plots/exp1/Figure_3_500MBf.png}
    %     \subcaption{Compression level vs CPU Usage.}
    % \end{subfigure}
    \caption{Performance of 500 MB tar files of doc, pdf, ppt, xml, and xls with EC2 instance c5.2xl.}
     \label{eval:exp1d}
  \end{figure}

  \item \textbf{EC2 instance c5.xl}
  
  % In this experiment, we showcase the performance analysis of different file sizes (50 MB, 100 MB, 250 MB, and 500 MB) for doc, pdf, ppt, xml, and xls files using an EC2 instance c5.xl. Figures~\ref{eval:exp2a} and ~\ref{eval:exp2d}
  % % ,~\ref{eval:exp2c},~\ref{eval:exp2d} 
  % illustrate three key metrics -- compression level with time and compression level with compression ratio for file sizes of 50 MB
  % % , 100MB, 250MB, 
  % and 500 MB. 
  
  The compression ratio analysis for the c5.xl instance type shows results consistent with the c5.2xl instance type in Experiment 1, demonstrating minimal variation across different file types as shown in Figures~\ref{eval:exp2a} and ~\ref{eval:exp2d}. For the pdf files, it ranges from 1.256 to 1.8542, while ppt files, it ranges from 1.2778 to 2.1059. For the doc files, it ranges between 3.40 and 5.528; for the xls files, it ranges from 5.96 to 9.78; and for xml files, it exhibits the widest range from 10.59 to 16.511. Similarly, the analysis of compression times follows the pattern observed with c5.2xl, albeit with varying specific values. At level 22, xml files require approximately 71 minutes to compress 500 MB tarballs, the maximum time among all file types, whereas pdf files take around 11 minutes, the minimum time recorded.
  
\begin{figure}[h!]
\centering
    \begin{subfigure}[b]{\MyColumn\columnwidth}
        \includegraphics[width=\MyWidth\linewidth]{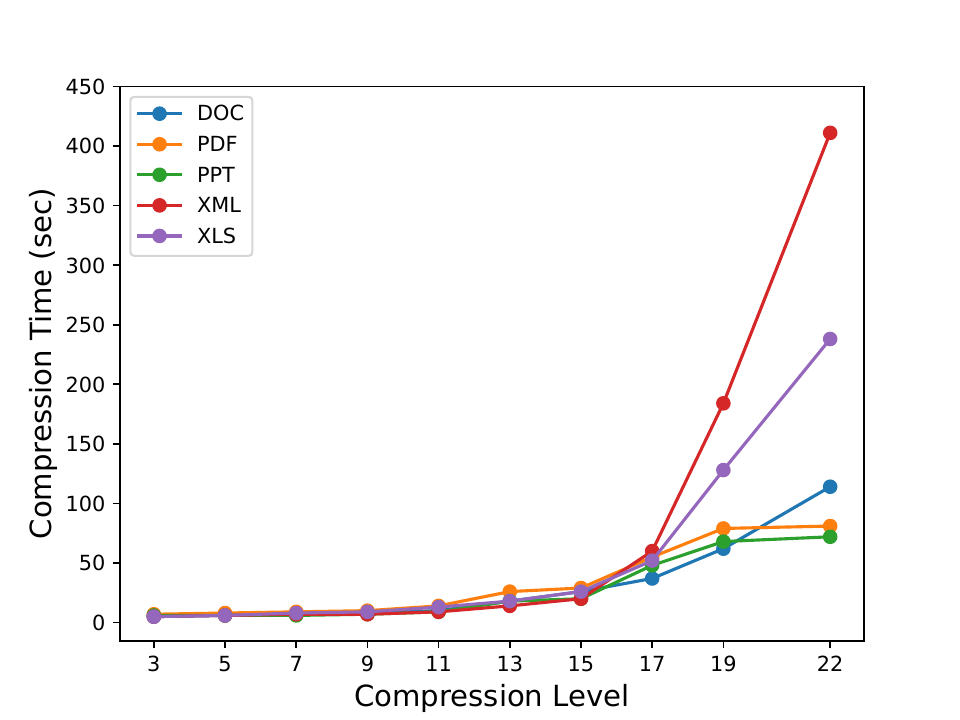}
        \subcaption{Compression Time}
    \end{subfigure}
\begin{subfigure}[b]{\MyColumn\columnwidth}
        \includegraphics[width=\MyWidth\linewidth]{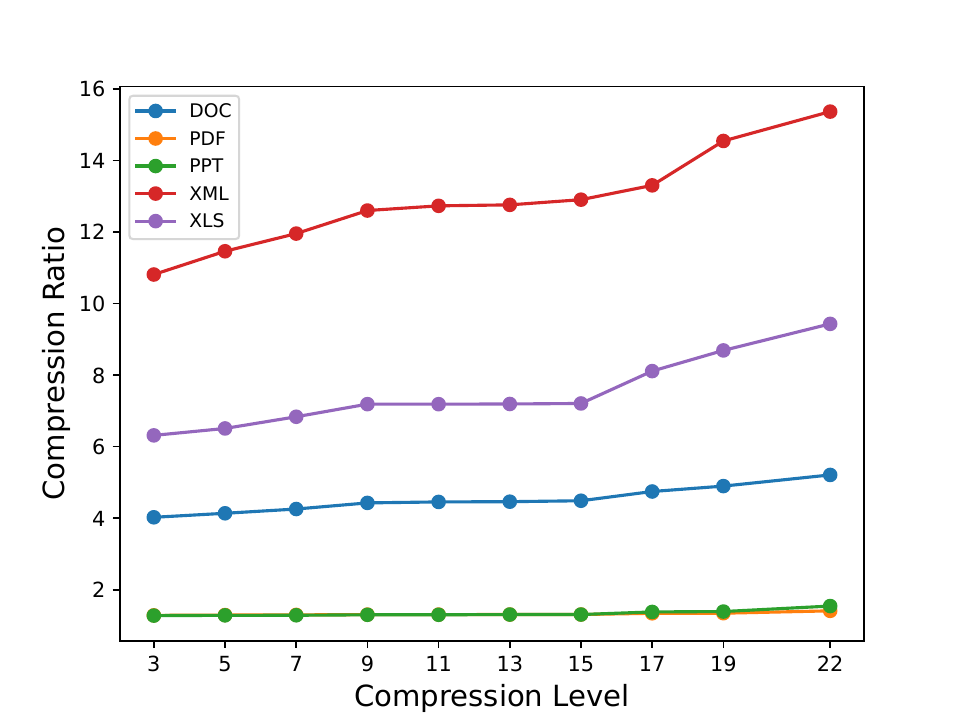}
        \subcaption{Compression Ratio}
    \end{subfigure}
    % \begin{subfigure}{0.23\textwidth}
    %     \includegraphics[width=\textwidth]{plots/exp2/Figure_3_50MBf.png}
    %     \subcaption{Compression level vs CPU Usage.}
    % \end{subfigure}
    \caption{Performance of 50 MB tar files of doc, pdf, ppt, xml, and xls with EC2 instance c5.xl.}
     \label{eval:exp2a}
  \end{figure}
 
\begin{figure}[h!]
\centering
    \begin{subfigure}[b]{\MyColumn\columnwidth}
        \includegraphics[width=\MyWidth\linewidth]{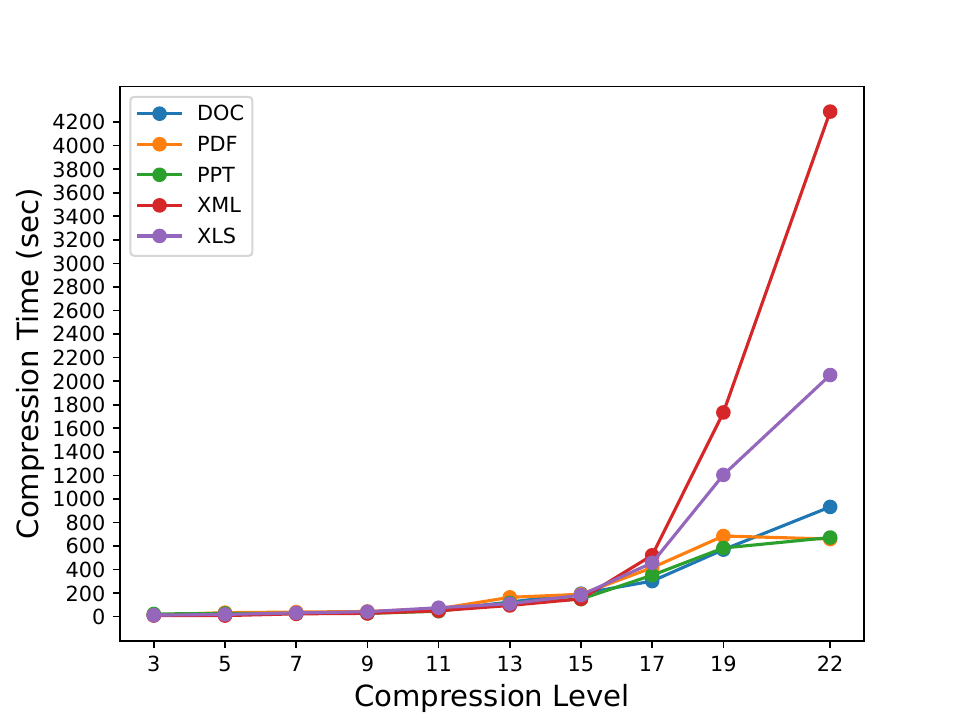}
        \subcaption{Compression Time}
    \end{subfigure}
\begin{subfigure}[b]{\MyColumn\columnwidth}
        \includegraphics[width=\MyWidth\linewidth]{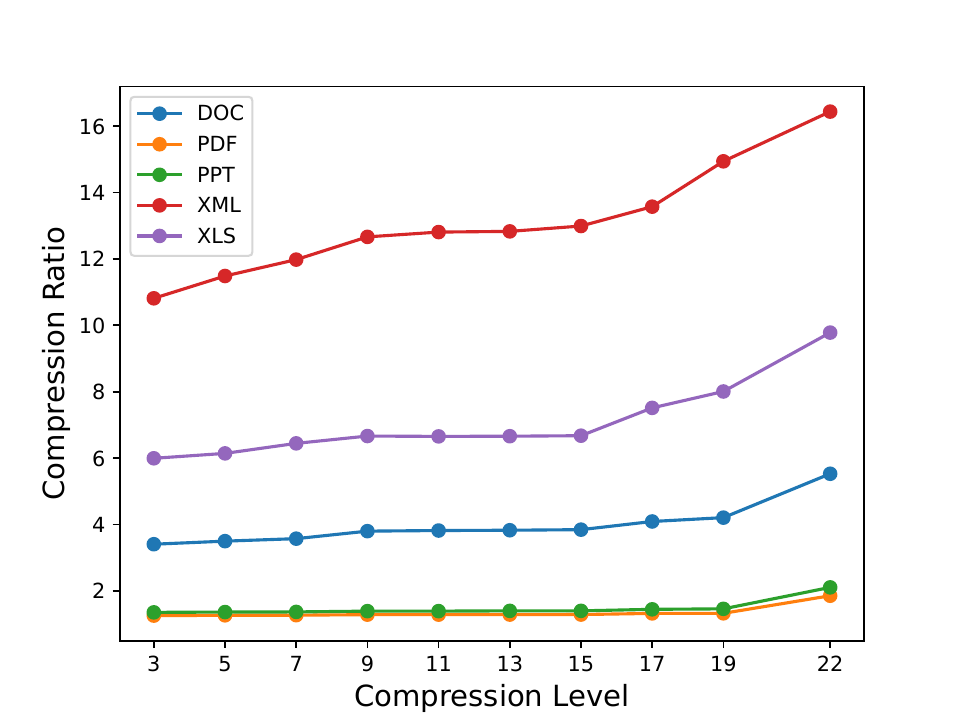}
        \subcaption{Compression Ratio}
    \end{subfigure}
    % \begin{subfigure}{0.23\textwidth}
    %     \includegraphics[width=\textwidth]{plots/exp2/Figure_3_500MBf.png}
    %     \subcaption{Compression level vs CPU Usage.}
    % \end{subfigure}
    \caption{Performance of 500 MB tar files of doc, pdf, ppt, xml, and xls with EC2 instance c5.xl.}
     \label{eval:exp2d}
  \end{figure}

  \item \textbf{EC2 instance m5.xl}
   % In this experiment, we showcase the performance analysis of different file sizes (50 MB, 100 MB, 250 MB, and 500 MB) for doc, pdf, ppt, xml, and xls files using an EC2 instance m5.xl. Figures ~\ref{eval:exp3a} and ~\ref{eval:exp3d}
   % % ,~\ref{eval:exp3c}, and ~\ref{eval:exp3d} 
   % illustrate three key metrics: compression level with time and compression level with compression ratio for file sizes of 50 MB
   % % , 100MB, 250MB, 
   % and 500 MB. 

   The analysis trend for the m5.xl instance type aligns with the c5.2xl and c5.xl instance types, as shown in experiments 1 and 2. The compression ratio analysis of m5.xl instance demonstrates minimal variation across different file types compared to c5.2xl instance and is almost the same as c5.xl instance. The compression time analysis of m5.xl instance follows the pattern observed with c5.2xl and c5.xl, albeit with varying specific values. At level 22, xml files require approximately 77 minutes to compress 500 MB tarballs, the maximum time among all file types, whereas pdf files take around 12 minutes, the minimum time recorded as shown in Figures ~\ref{eval:exp3a} and ~\ref{eval:exp3d}.
    \begin{figure}[h!]
\centering
    \begin{subfigure}[b]{\MyColumn\columnwidth}
    \includegraphics[width=\MyWidth\linewidth]{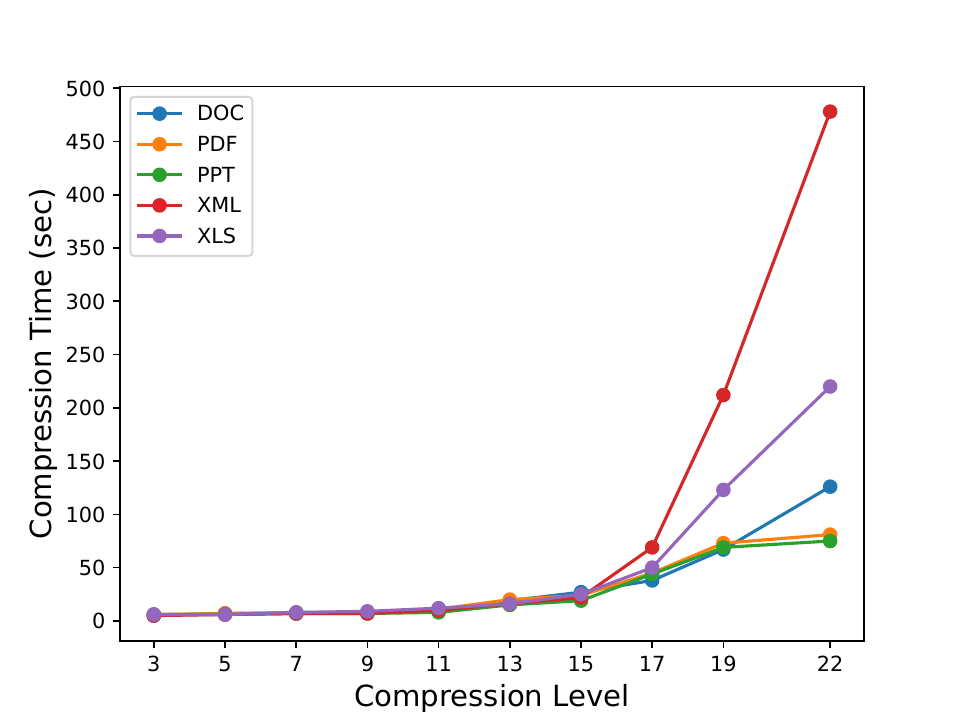}
        \subcaption{Compression Time}
    \end{subfigure}
\begin{subfigure}[b]{\MyColumn\columnwidth}
        \includegraphics[width=\MyWidth\linewidth]{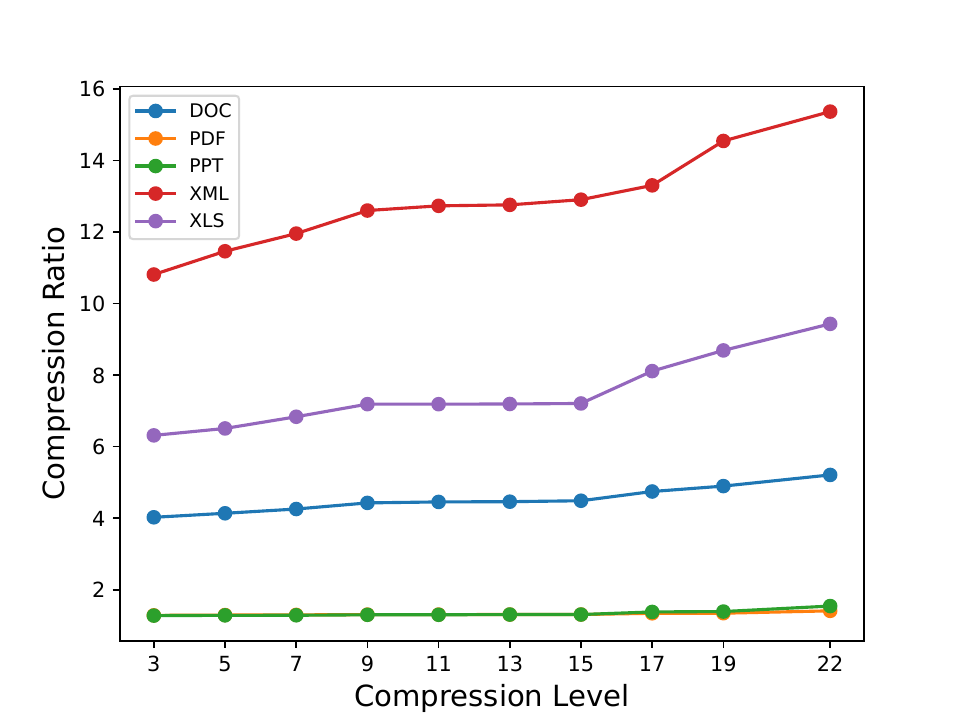}
        \subcaption{Compression Ratio}
    \end{subfigure}
    % \begin{subfigure}{0.23\textwidth}
    %     \includegraphics[width=\textwidth]{plots/exp3/Figure_3_50MBf.png}
    %     \subcaption{Compression level vs CPU Usage.}
    % \end{subfigure}
    \caption{Performance of 50 MB tar files of doc, pdf, ppt, xml, and xls with EC2 instance m5.xl.}
     \label{eval:exp3a}
  \end{figure}

   \begin{figure}[h!]
\centering
   \begin{subfigure}[b]{\MyColumn\columnwidth}
        \includegraphics[width=\MyWidth\linewidth]{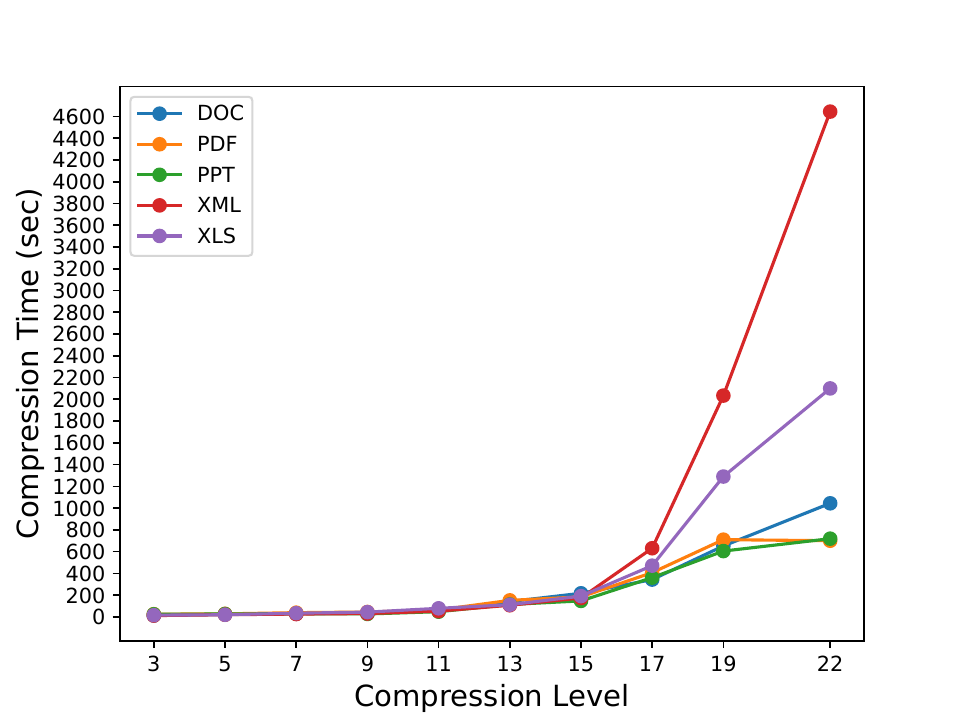}
        \subcaption{Compression Time}
    \end{subfigure}
\begin{subfigure}[b]{\MyColumn\columnwidth}
        \includegraphics[width=\MyWidth\linewidth]{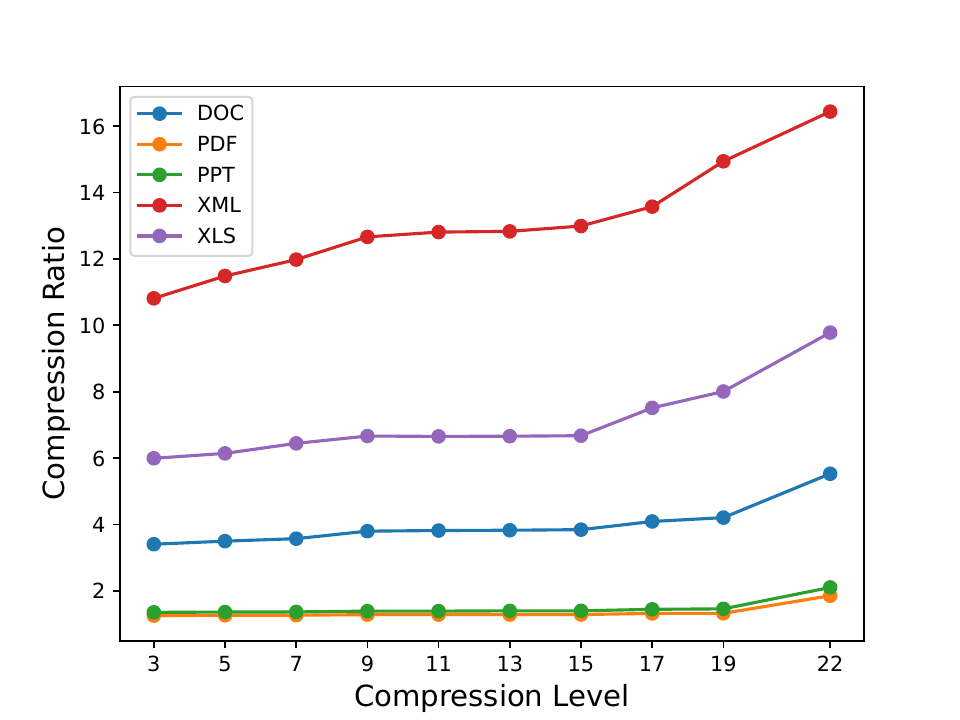}
        \subcaption{Compression Ratio}
    \end{subfigure}
    % \begin{subfigure}{0.23\textwidth}
    %     \includegraphics[width=\textwidth]{plots/exp3/Figure_3_500MBf.png}
    %     \subcaption{Compression level vs CPU Usage.}
    % \end{subfigure}
    \caption{Performance of 500 MB tar files of doc, pdf, ppt, xml, and xls with EC2 instance m5.xl.}
     \label{eval:exp3d}
  \end{figure}

\item \textbf{EC2 instance t2.xl}

% In this experiment, we showcase the performance analysis of different file sizes (50 MB, 100 MB, 250 MB, and
% 500 MB) for doc, pdf, ppt, xml, and xls files using an EC2 instance t2.xl. Figures~\ref{eval:exp4a} and~\ref{eval:exp4d} illustrate three key metrics -- compression level with time and compression level with compression ratio for 50 MB and 500 MB files. 

The compression ratio analysis of the t2.xl instance shows that the highest compression ratio is achieved at level 22 where xml files achieve the highest compression ratios, followed by xls, doc, ppt, and pdf files as shown in Figures~\ref{eval:exp4a} and~\ref{eval:exp4d}. 
%The compression ratio analysis of the t2.xl instance shows a similar trend to the c5.2xl, c5.xl, and m5.xl instances, with minimal variation across different file types.

As the compression levels increase, the time required for compression also increases, with xml files taking the maximum time and pdf files taking the minimum time to compress.
At level 22, xml files require approximately 85 minutes to compress 500 MB tarballs and around 8 minutes for 50 MB tarballs on a t2.xl instance, the longest time among all file types. In contrast, pdf files take about 13 minutes for 500 MB tarballs and around 1 minute for 50 MB tarballs on a t2.xl instance.

    \begin{figure}[h!]
\centering
    \begin{subfigure}[b]{\MyColumn\columnwidth}
    \includegraphics[width=\MyWidth\linewidth]{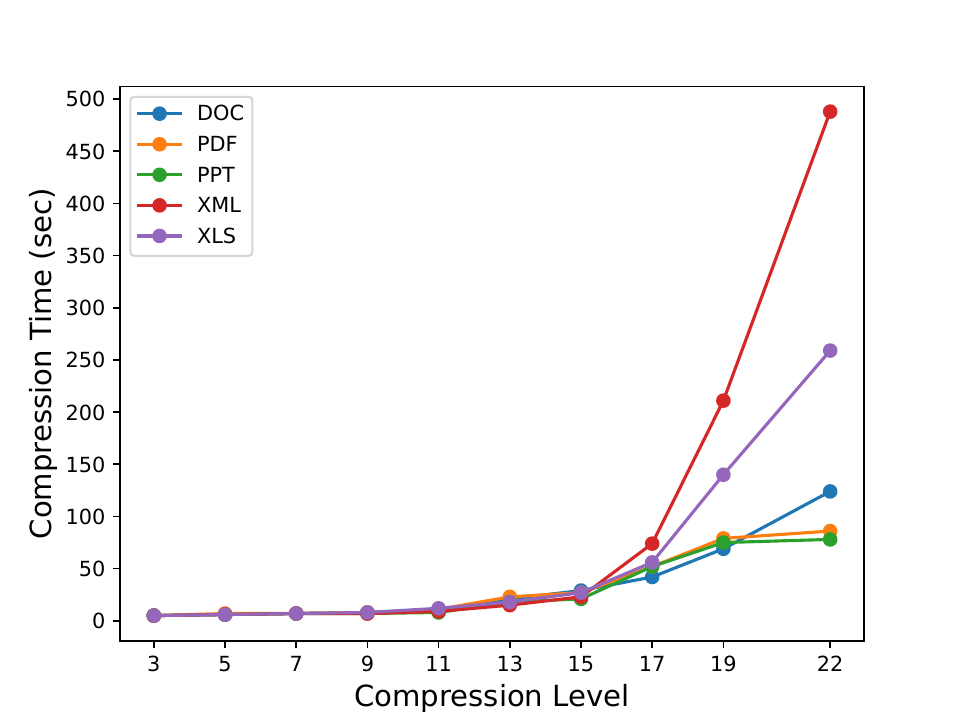}
        \subcaption{Compression Time}
    \end{subfigure}
\begin{subfigure}[b]{\MyColumn\columnwidth}
    \includegraphics[width=\MyWidth\linewidth]{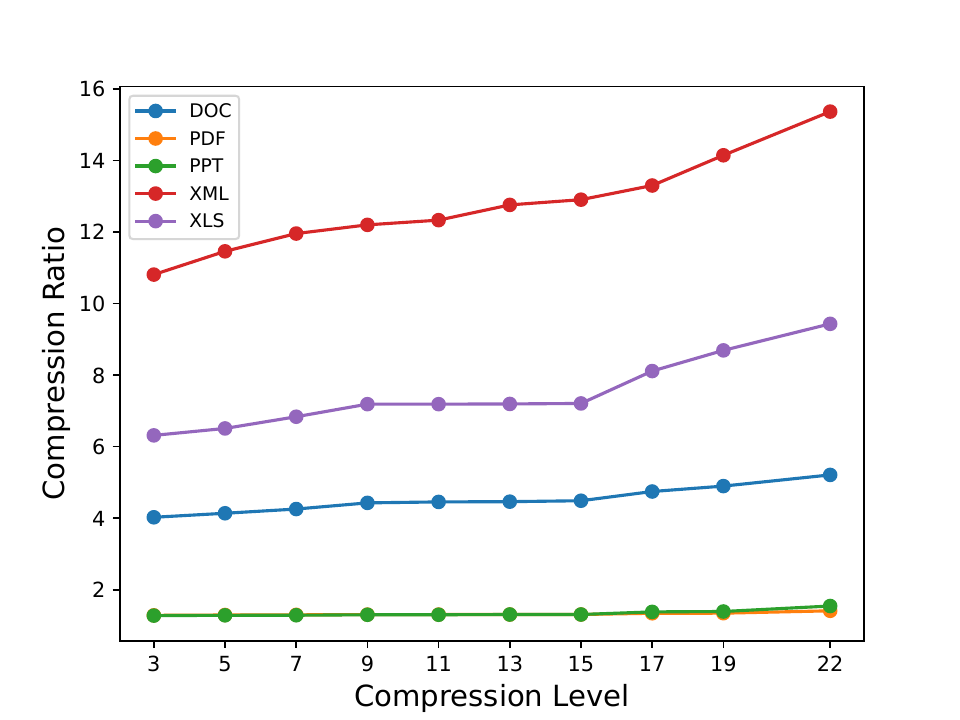}
        \subcaption{Compression Ratio}
    \end{subfigure}
    % \begin{subfigure}{0.23\textwidth}
    %     \includegraphics[width=\textwidth]{plots/exp3/Figure_3_50MBf.png}
    %     \subcaption{Compression level vs CPU Usage.}
    % \end{subfigure}
    \caption{Performance of 50 MB tar files of doc, pdf, ppt, xml, and xls with EC2 instance t2.xl.}
     \label{eval:exp4a}
  \end{figure}
   \begin{figure}[h!]
\centering
    \begin{subfigure}[b]{\MyColumn\columnwidth}
    \includegraphics[width=\MyWidth\linewidth]{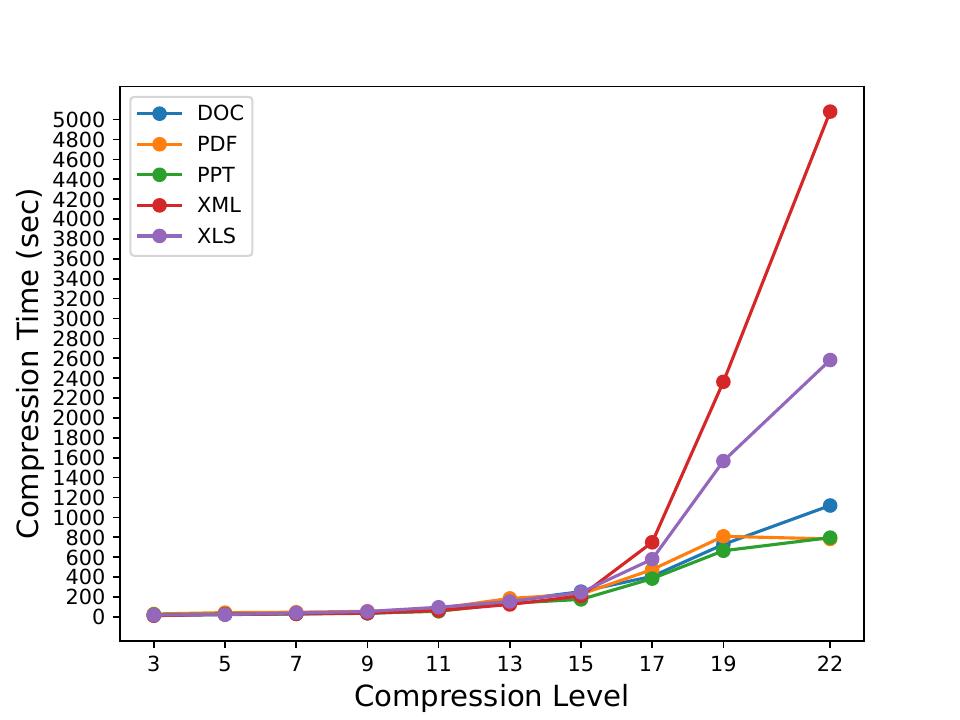}
        \subcaption{Compression Time}
    \end{subfigure}
\begin{subfigure}[b]{\MyColumn\columnwidth}
    \includegraphics[width=\MyWidth\linewidth]{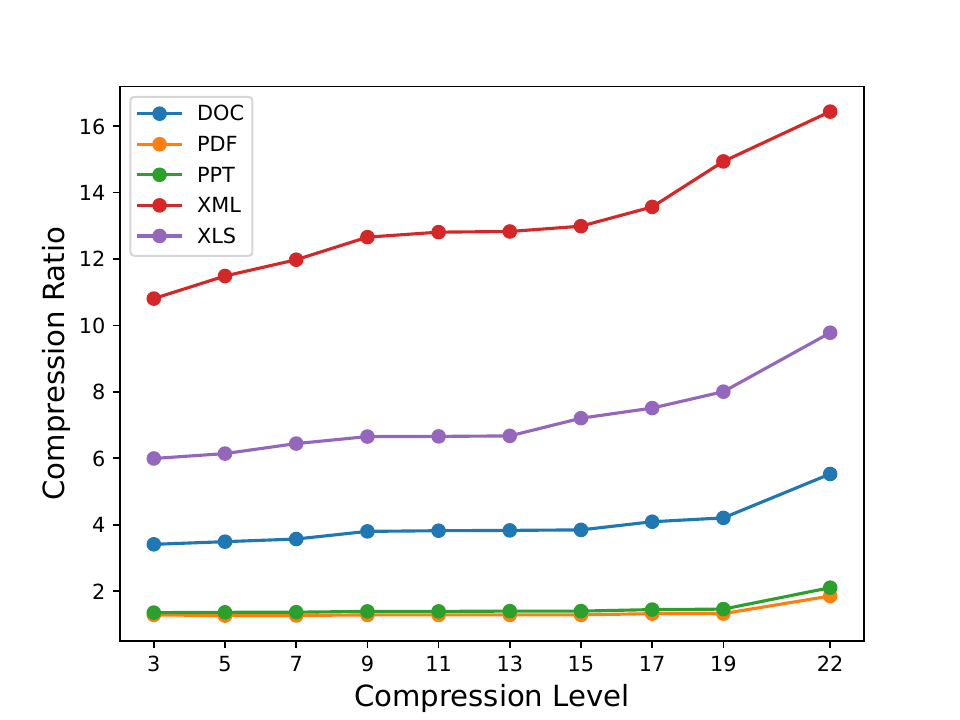}
        \subcaption{Compression Ratio}
    \end{subfigure}
    % \begin{subfigure}{0.23\textwidth}
    %     \includegraphics[width=\textwidth]{plots/exp3/Figure_3_500MBf.png}
    %     \subcaption{Compression level vs CPU Usage.}
    % \end{subfigure}
    \caption{Performance of 500 MB tar files of doc, pdf, ppt, xml, and xls with EC2 instance t2.xl.}
     \label{eval:exp4d}
  \end{figure}

\item \textbf{EC2 instance t3.xl}
% In this experiment, we showcase the performance analysis of different file sizes (50 MB, 100 MB, 250 MB, and
% 500 MB) for doc, pdf, ppt, xml, and xls files using an EC2 instance t3.xl. Figures~\ref{eval:exp5a} and~\ref{eval:exp5d} illustrate three key metrics -- compression level with time and compression level with compression ratio for 50 MB and 500 MB files. 

The compression ratio and compression time analysis of the t3.xl instance shows a similar trend to the c5.2xl, c5.xl, m5.xl, and t2.xl instances, with minimal variation across different file types.
%The compression time analysis of t3.xl instance follows the pattern observed with c5.2xl, c5.xl, m5.xl, and t2.xl instances, albeit with varying specific values.
At level 22, xml files require approximately 102 minutes to compress 500 MB tarballs and around 12 minutes for 50 MB tarballs on a t3.xl instance, the longest time among all file types. In contrast, pdf files take about 15 minutes for 500 MB tarballs and around 2 minutes for 50 MB tarballs on a t3.xl instance as shown in Figures~\ref{eval:exp5a} and~\ref{eval:exp5d}.
   \begin{figure}[h!]
\centering
   \begin{subfigure}[b]{\MyColumn\columnwidth}
    \includegraphics[width=\MyWidth\linewidth]{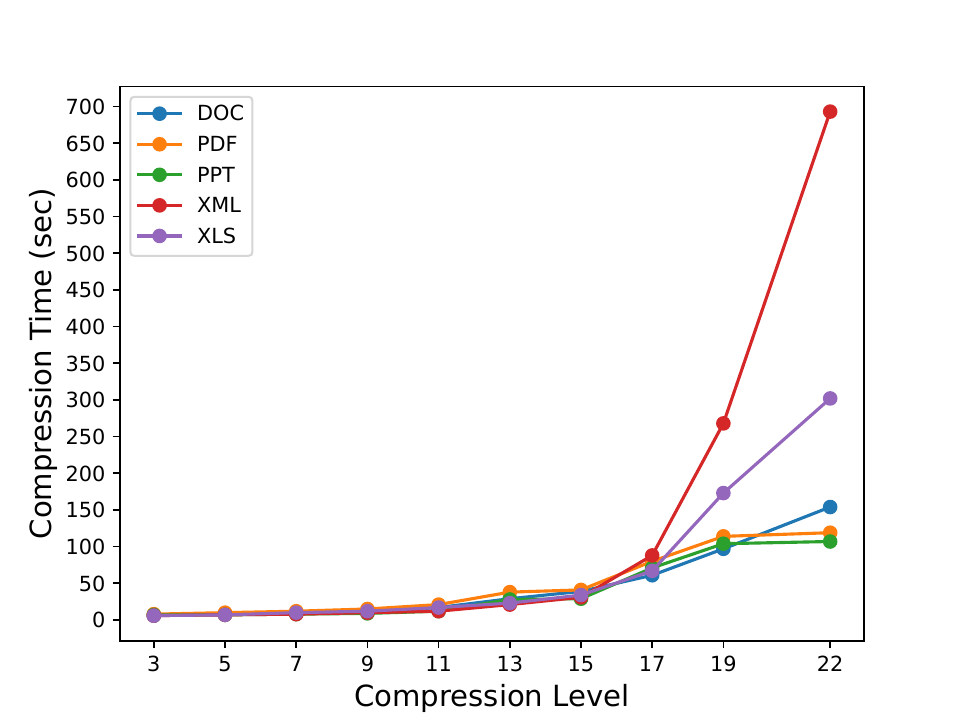}
        \subcaption{Compression Time}
    \end{subfigure}
\begin{subfigure}[b]{\MyColumn\columnwidth}
    \includegraphics[width=\MyWidth\linewidth]{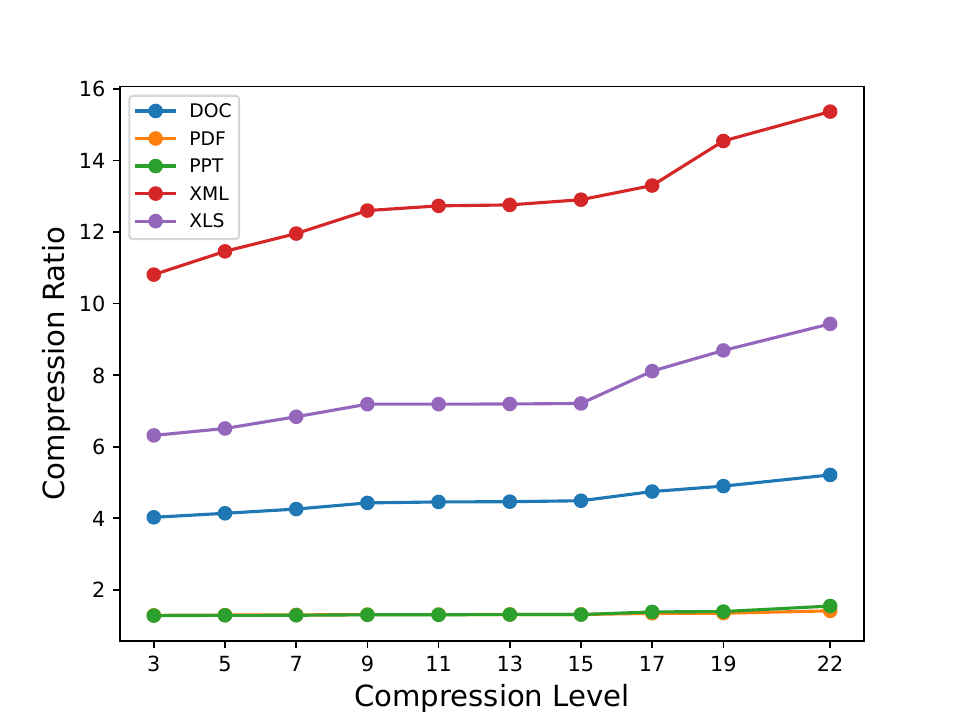}
        \subcaption{Compression Ratio}
    \end{subfigure}
    % \begin{subfigure}{0.23\textwidth}
    %     \includegraphics[width=\textwidth]{plots/exp3/Figure_3_500MBf.png}
    %     \subcaption{Compression level vs CPU Usage.}
    % \end{subfigure}
    \caption{Performance of 50 MB tar files of doc, pdf, ppt, xml, and xls with EC2 instance t3.xl.}
     \label{eval:exp5a}
  \end{figure}
  \begin{figure}[h!]
\centering
   \begin{subfigure}[b]{\MyColumn\columnwidth}
    \includegraphics[width=\MyWidth\linewidth]{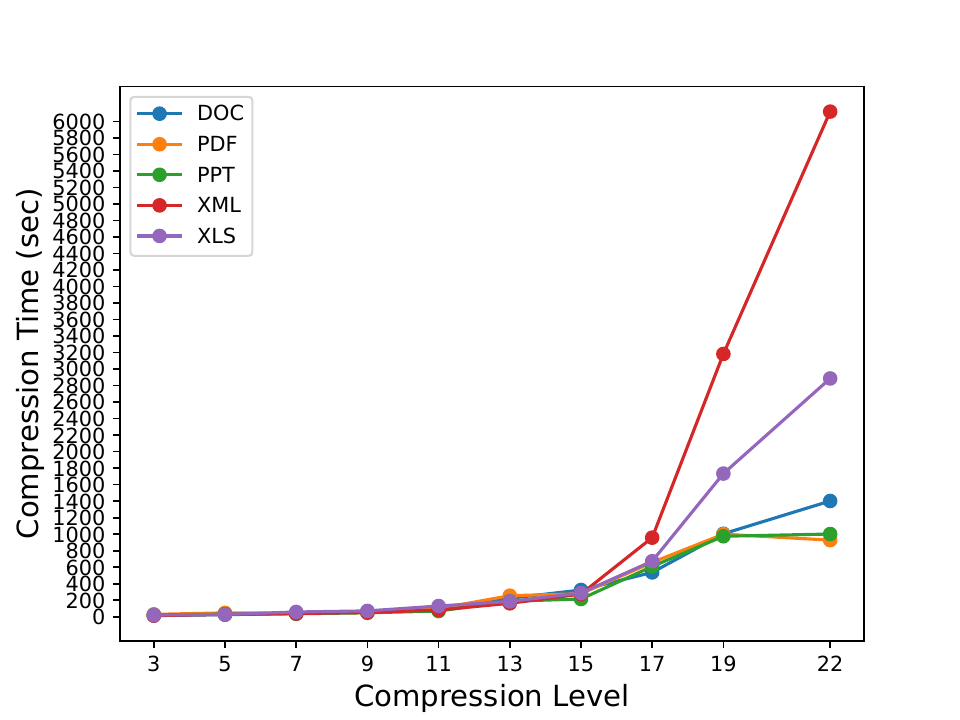}
        \subcaption{Compression Time}
    \end{subfigure}
\begin{subfigure}[b]{\MyColumn\columnwidth}
    \includegraphics[width=\MyWidth\linewidth]{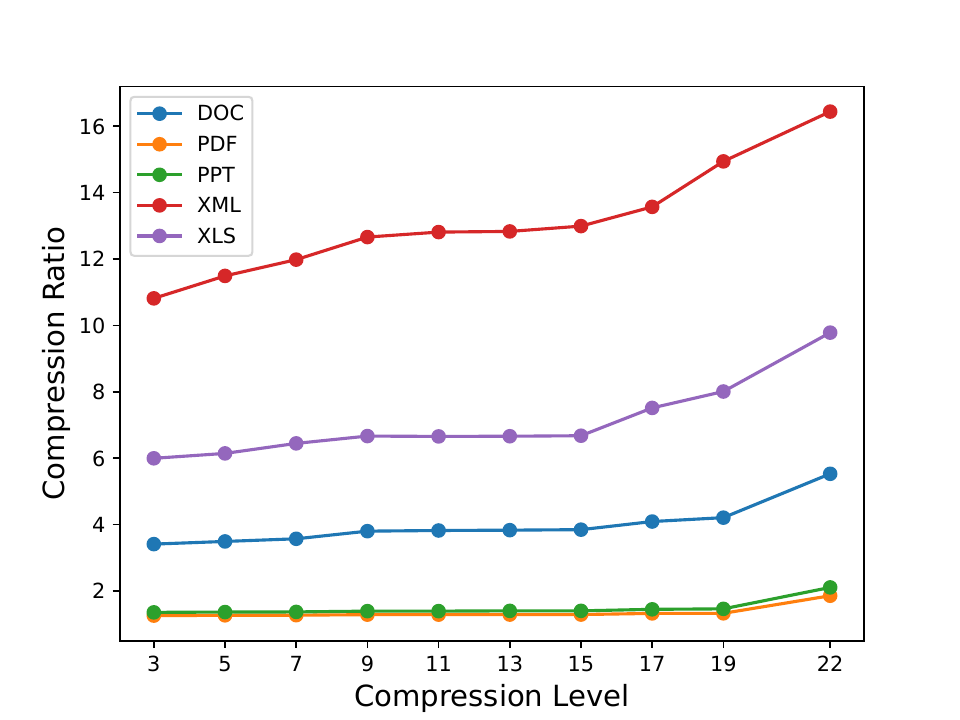}
        \subcaption{Compression Ratio}
    \end{subfigure}
    % \begin{subfigure}{0.23\textwidth}
    %     \includegraphics[width=\textwidth]{plots/exp3/Figure_3_500MBf.png}
    %     \subcaption{Compression level vs CPU Usage.}
    % \end{subfigure}
    \caption{Performance of 500 MB tar files of doc, pdf, ppt, xml, and xls with EC2 instance t3.xl.}
     \label{eval:exp5d}
  \end{figure}
  
\end{enumerate}

\begin{table*}[h]
\centering
% \resizebox{\columnwidth}{!}{%
\resizebox{\textwidth}{!}{%
\begin{tabular}{|c|c|c|c|c|c|c|c|c|c|c|}
\hline
\textbf{Instance type} & \multicolumn{2}{c|}{\textbf{c5.2xl}} & \multicolumn{2}{c|}{\textbf{c5.xl}} & \multicolumn{2}{c|}{\textbf{m5.xl}} & \multicolumn{2}{c|}{\textbf{t3.xl}} & \multicolumn{2}{c|}{\textbf{t2.xl}} \\ \hline
\textbf{Compression} & \multicolumn{1}{c|}{\textbf{Compression}} & \textbf{Compression} & \multicolumn{1}{c|}{\textbf{Compression}} & \textbf{Compression} & \multicolumn{1}{c|}{\textbf{Compression}} & \textbf{Compression} & \multicolumn{1}{c|}{\textbf{Compression}} & \textbf{Compression} & \multicolumn{1}{c|}{\textbf{Compression}} & \textbf{Compression} \\
\textbf{Level} & \multicolumn{1}{c|}{\textbf{Time} (sec)} & \textbf{Ratio}  & \multicolumn{1}{c|}{\textbf{Time} (sec)} & \textbf{Ratio} & \multicolumn{1}{c|}{\textbf{Time} (sec)} & \textbf{Ratio} & \multicolumn{1}{c|}{\textbf{Time} (sec)} & \textbf{Ratio} & \multicolumn{1}{c|}{\textbf{Time} (sec)} & \textbf{Ratio} \\ \hline
3 & 24 & 1.256 & 14 & 1.256 & 25 & 1.256 & 29 & 1.256 & 28 & 1.256 \\ \hline
5 & 33 & 1.2641 & 34 & 1.2641 & 28 & 1.2641 & 47 & 1.2641 & 42 & 1.2641 \\ \hline
7 & 36 & 1.2684 & 39 & 1.2684 & 39 & 1.2684 & 43 & 1.2684 & 46 & 1.2684 \\ \hline
9 & 41 & 1.2845 & 44 & 1.2845 & 45 & 1.2845 & 60 & 1.2845 & 55 & 1.2845 \\ \hline
11 & 61 & 1.2854 & 67 & 1.2854 & 64 & 1.2854 & 100 & 1.2854 & 84 & 1.2854 \\ \hline
13 & 137 & 1.2867 & 164 & 1.2867 & 152 & 1.2867 & 255 & 1.2867 & 185 & 1.2867 \\ \hline
15 & 176 & 1.2874 & 190 & 1.2874 & 184 & 1.2873 & 279 & 1.2873 & 227 & 1.2873 \\ \hline
17 & 372 & 1.3224 & 416 & 1.3223 & 407 & 1.3223 & 658 & 1.3223 & 475 & 1.3223 \\ \hline
19 & 639 & 1.3248 & 685 & 1.3248 & 710 & 1.3248 & 1000 & 1.3248 & 809 & 1.3248 \\ \hline
22 & 634 & 1.8542 & 659 & 1.8542 & 700 & 1.8542 & 928 & 1.8542 & 783 & 1.8542 \\ \hline
\end{tabular}%
% }
}
\vspace{0.5em}
\caption{Compression Time and Compression Ratio for different Compression Levels for 500 MB pdf files on different EC2 instances.}
\label{tab:my-tablea}
\end{table*} 
\begin{table*}[h]
\centering
 \resizebox{\textwidth}{!}{%
\begin{tabular}{|c|c|c|c|c|c|c|c|c|c|c|}
\hline
\textbf{Instance type} & \multicolumn{2}{c|}{\textbf{c5.2xl}} & \multicolumn{2}{c|}{\textbf{c5.xl}} & \multicolumn{2}{c|}{\textbf{m5.xl}} & \multicolumn{2}{c|}{\textbf{t3.xl}} & \multicolumn{2}{c|}{\textbf{t2.xl}} \\ \hline
\textbf{Compression} & \multicolumn{1}{c|}{\textbf{Compression}} & \textbf{Compression} & \multicolumn{1}{c|}{\textbf{Compression}} & \textbf{Compression} & \multicolumn{1}{c|}{\textbf{Compression}} & \textbf{Compression} & \multicolumn{1}{c|}{\textbf{Compression}} & \textbf{Compression} & \multicolumn{1}{c|}{\textbf{Compression}} & \textbf{Compression} \\
\textbf{Level} & \multicolumn{1}{c|}{\textbf{Time} (sec)} & \textbf{Ratio}  & \multicolumn{1}{c|}{\textbf{Time} (sec)} & \textbf{Ratio} & \multicolumn{1}{c|}{\textbf{Time} (sec)} & \textbf{Ratio} & \multicolumn{1}{c|}{\textbf{Time} (sec)} & \textbf{Ratio} & \multicolumn{1}{c|}{\textbf{Time} (sec)} & \textbf{Ratio} \\ \hline
3 & 13 & 10.813 & 10 & 10.8134 & 12 & 10.81341 & 14 & 10.813 & 12 & 10.81 \\ \hline
5 & 26 & 11.485 & 19 & 11.4857 & 20 & 11.48576 & 29 & 11.485 & 25 & 11.49 \\ \hline
7 & 22 & 12.0465 & 24 & 11.9796 & 26 & 11.97966 & 39 & 11.979 & 30 & 11.98 \\ \hline
9 & 27 & 12.744 & 28 & 12.6646 & 31 & 12.66465 & 51 & 12.66 & 37 & 12.66 \\ \hline
11 & 43 & 12.887 & 50 & 12.8087 & 53 & 12.80873 & 82 & 12.808 & 63 & 12.81 \\ \hline
13 & 87 & 12.908 & 95 & 12.83 & 107 & 12.83007 & 163 & 12.83 & 124 & 12.83 \\ \hline
15 & 144 & 13.069 & 151 & 12.9911 & 174 & 12.9912 & 275 & 12.99 & 210 & 12.99 \\ \hline
17 & 521 & 13.636 & 521 & 13.5744 & 631 & 13.57449 & 958 & 13.57 & 749 & 13.57 \\ \hline
19 & 1732 & 15 & 1734 & 14.9402 & 2034 & 14.94025 & 3183 & 14.94 & 2363 & 14.94 \\ \hline
22 & 4208 & 16.414 & 4289 & 16.4381 & 4644 & 16.43816 & 6118 & 16.438 & 5080 & 16.44 \\ \hline
\end{tabular}%
} 
\vspace{0.5em}
\caption{Compression Time and Compression Ratio for different Compression Levels for 500 MB xml files on different EC2 instances.}
\label{tab:my-tablec}
\end{table*}

\section{Analysis}
\noindent Based on our comprehensive experiments, we observe the following for compression ratio, compression time, and compression levels across various file types (doc, pdf, ppt, xls, and xml), tarball file sizes (50 MB, 100 MB, 250 MB, and 500 MB), and EC2 instances (c5.2xl, c5.xl, m5.xl, t2.xl, and t3.xl). 

Let $g_f(\ell)$ denote the observed gap at compression level $\ell \in \{3,\dots,22\}$ for file type $f \in \{\text{doc}, \text{pdf}, \text{ppt}, \text{xls}, \text{xml}\}$. 
We define the gap envelope over levels $[a,b]$ as 
\[
\Delta_{[a,b]} = \left( \min_{\ell \in [a,b]} g_{\text{pdf}}(\ell), \; \min_{\ell \in [a,b]} g_{\text{xml}}(\ell) \right),
\]
and say $\Delta_{[a,b]} \gg \Delta_{[c,d]}$ if both components are strictly larger.
\begin{figure}[h!]
\centering
  \begin{subfigure}[b]{\MyColumn\columnwidth}
    \includegraphics[width=\MyWidth\linewidth]{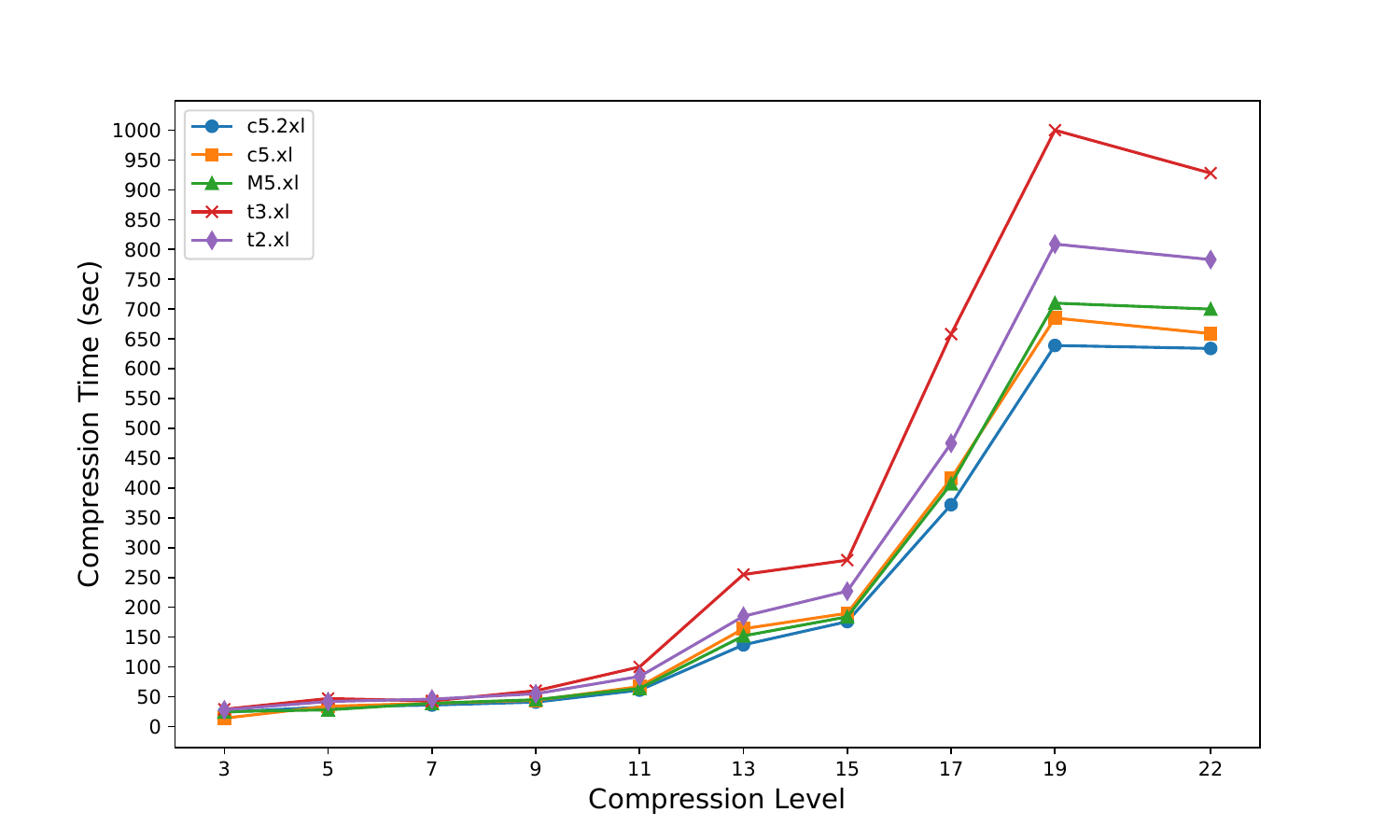}
        \subcaption{pdf file type.}
    \end{subfigure}
     \begin{subfigure}[b]{\MyColumn\columnwidth}
    \includegraphics[width=\MyWidth\linewidth]{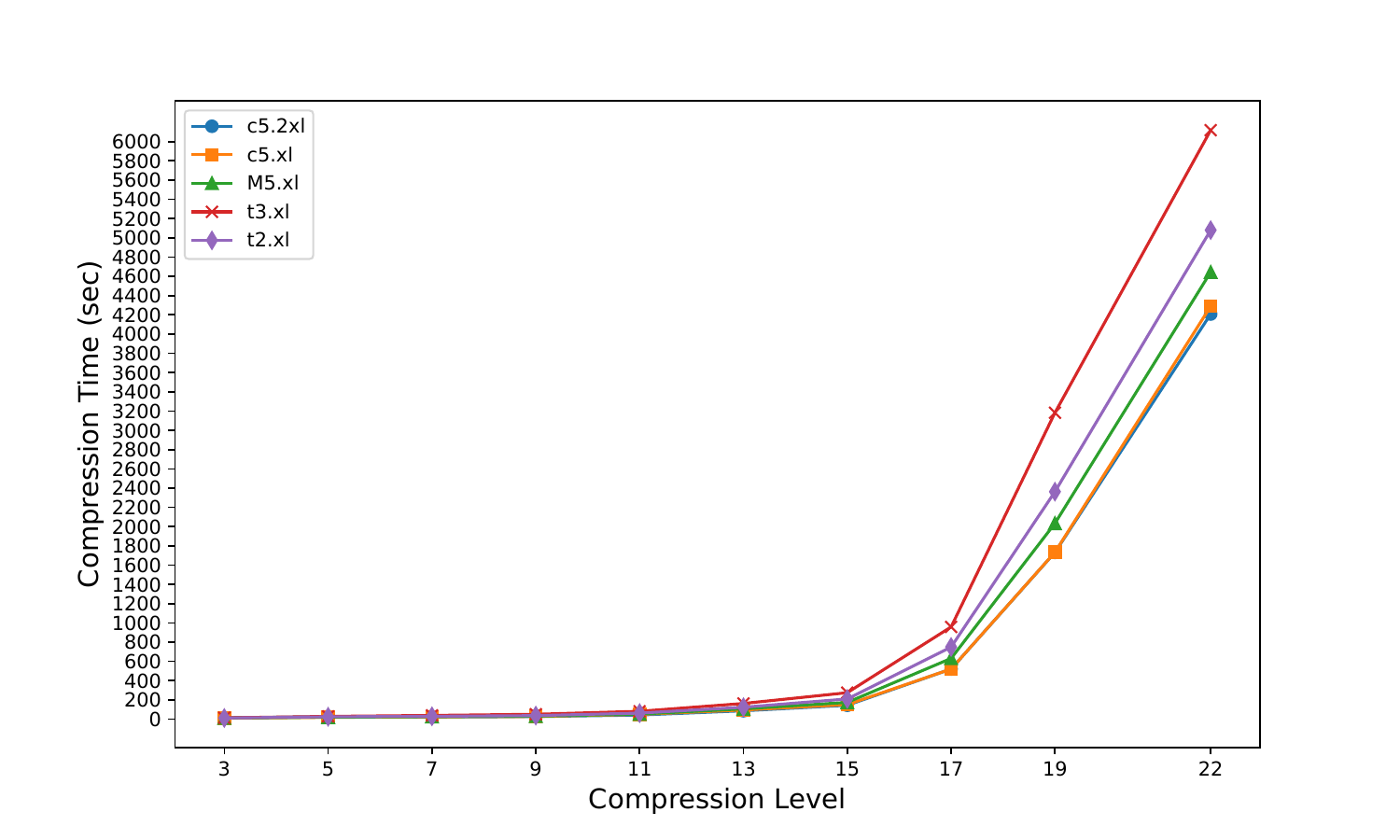}
        \subcaption{xml file type.}
    \end{subfigure}
    \caption{Compression Time for different Compression Levels with EC2 instances  c5.2xl, c5.xl, m5.xl, t2.xl and t3.xl of 500 MB tarball file.}
     \label{result:3}
\end{figure} 
\begin{figure*}[h!]
    \centering
 \begin{subfigure}[b]{0.32\textwidth}
        \centering
        \includegraphics[width=\linewidth]{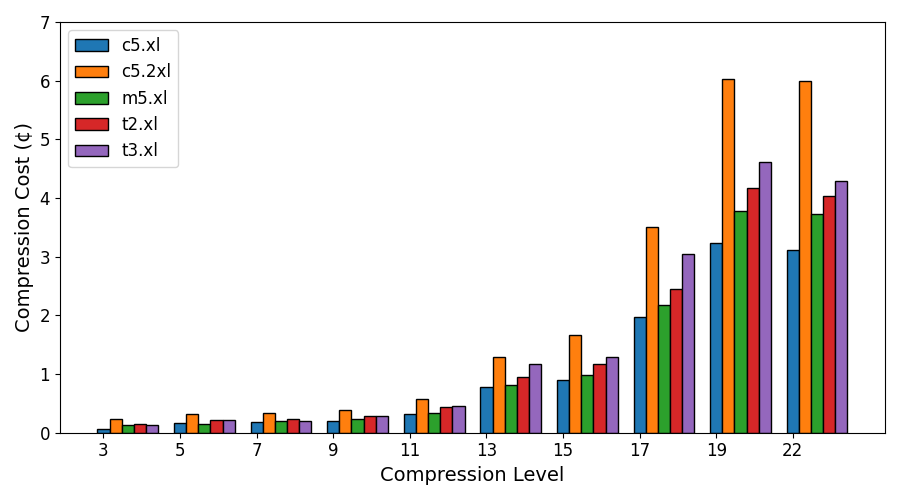}
        \caption{DOC files}
        \label{fig:cost_doc}
    \end{subfigure}
    \hfill
    \begin{subfigure}[b]{0.32\textwidth}
        \centering
        \includegraphics[width=\linewidth]{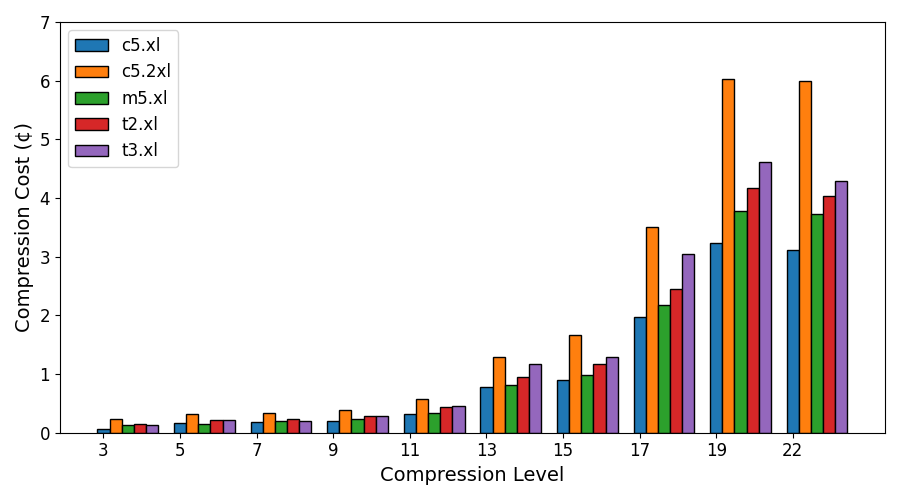}
        \caption{PDF files}
        \label{fig:cost_pdf}
    \end{subfigure}
    \hfill
    \begin{subfigure}[b]{0.32\textwidth}
        \centering
        \includegraphics[width=\linewidth]{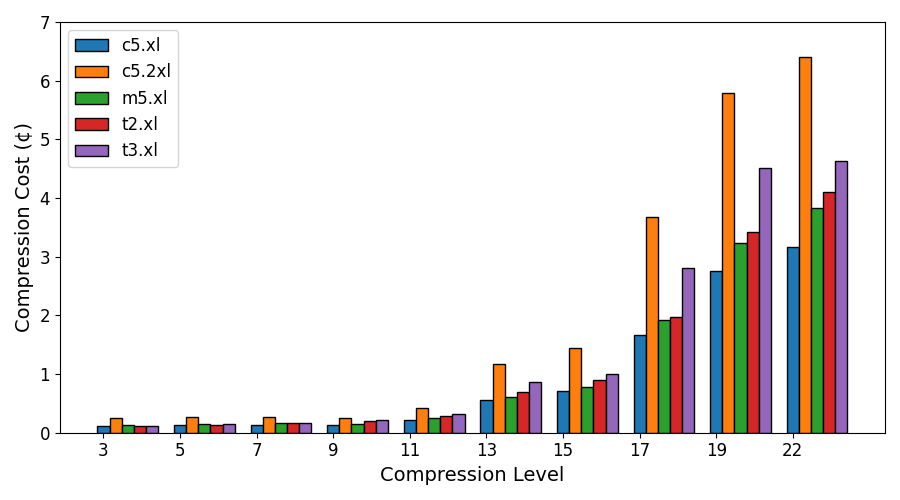}
        \caption{PPT files}
        \label{fig:cost_ppt}
    \end{subfigure}
    \hfill
    \begin{subfigure}[b]{0.32\textwidth}
        \centering
        \includegraphics[width=\linewidth]{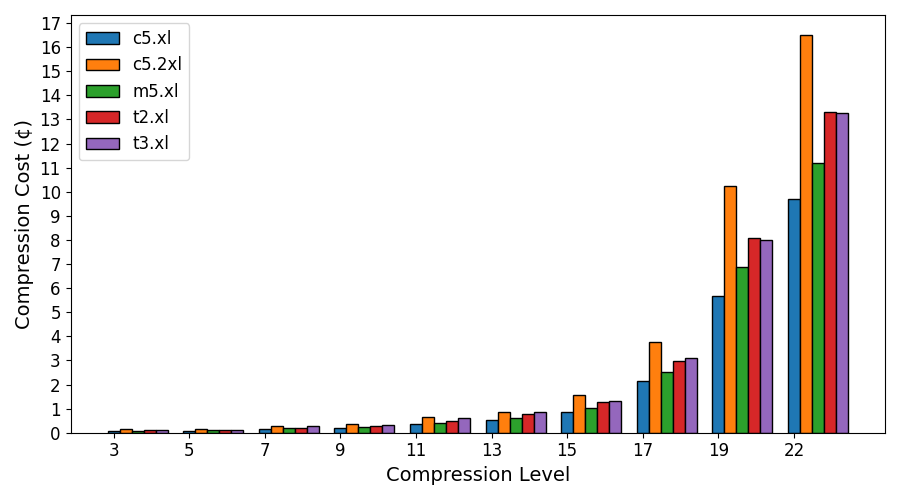}
        \caption{XLS files}
        \label{fig:cost_xls}
    \end{subfigure}
    \hspace{0.1cm}
    \begin{subfigure}[b]{0.32\textwidth}
        \centering
        \includegraphics[width=\linewidth]{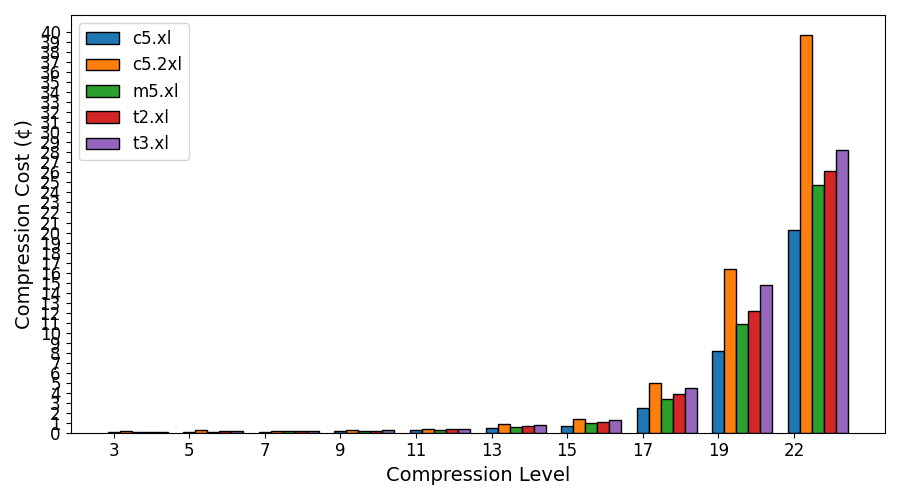}
        \caption{XML files}
        \label{fig:cost_xml}
    \end{subfigure}

    \caption{Compression cost (in \textcent) across various compression levels for 500 MB tar files of different types, evaluated on EC2 instances.}
    \label{fig:cost_combined}
\end{figure*}
\subsection{Compression Ratio}
\begin{itemize}[label=\textbullet]
    \item \textbf{Range} Lowest compression ratio is observed at level 3 and highest at level 22 (refer to Figure~\ref{eval:exp1a}(b) to  Figure~\ref{eval:exp5d}(b)).
    The minimum gap between levels 3 and 22 is 0.1248, observed for pdf files, while the maximum gap is 5.63, observed for xml files. %as shown in Table~\ref{tab:my-tablea}. 
    % (refer to Table [\ref{tab:my-table1}] to Table [\ref{tab:my-table13}]).
    \item \textbf{Minimum} Pdf files show the least compression ratio, ranging from 1.256 to 1.8542  across all levels.% (refer to Table~\ref{tab:my-tablea} and Table~\ref{tab:my-tablec}).
    % (refer to Table [\ref{tab:my-table1}] to Table [\ref{tab:my-table13}]). 
    The trend for pdf files is a flat line, which indicates a minimal variation in compression ratios.
    \item \textbf{Maximum} Xml files exhibit the highest compression ratio among all file types, ranging from 10.5977 to 16.5119 across all levels.
    % (refer to Table [\ref{tab:my-table1}] to Table [\ref{tab:my-table13}]).
    \item \textbf{Distribution} Compression ratio shows a small improvement from level 3 to 15, with a slightly larger increase from level 17 to 19 and a big jump at level 22 (refer to Figure~\ref{eval:exp1a}(b) to  Figure~\ref{eval:exp5d}(b)).
    For the pdf files, the compression ratio shows a little improvement from 0.0005-0.0161 between levels 3-15, a slightly large increase of 0.0024-0.035 between levels 15-19, and a significant jump from 0.0659-0.5294 at level 22.
    For the xml files, the compression ratio shows a little improvement from 0.02-0.9 between levels 3-15, a slightly large increase of 0.4-1.37 between levels 15-19, and a significant jump from 0.82-1.498 at level 22.
    \item \textbf{Optimum} Level 9 provides a sweet spot, offering a good compression ratio.
    \[\Delta_{3 \text{--} 22} \gg \Delta_{9 \text{--} 22}\]
    \text{Maximum gap for pdf and xml is} \[(0.5982, 5.63) \gg (0.5697, 3.774)\]
    \text{Minimum gap for pdf and xml is} \[(0.1248, 4.554) \gg (0.1057, 2.7652)\]
\end{itemize}
       
\subsection{Compression Time}
    \begin{itemize}[label=\textbullet]
        \item \textbf{Range} The minimum compression times are observed at level 3, and the maximum was at level 22 (refer to Figure~\ref{eval:exp1a}(a) to  Figure~\ref{eval:exp5d}(a)).
        % The reason being pretty obvious that time is compensated for getting better compression ratios.
        The minimum gap between levels 3 and 22 is 63 %for c5.2xl 
        seconds, observed for ppt files, while the maximum is 6104 seconds, %for t3.xl
        observed for the xml files. %(refer to Table~\ref{tab:my-tablec}).
        Compression time varies with file size: The minimum compression times are seen for 50 MB tarballs and the maximum for 500 MB tarballs.
        The maximum speed of 400 Mbps %for c5.xl 
        for xml file types is observed at level 3 for 500 MB tarballs, while the minimum speed of 0.6538 Mbps %for t3.xl
        is noted at level 22 for 500 MB tarballs. %as shown in Table~\ref{tab:my-tablea} and Table~\ref{tab:my-tablec}.
        The maximum and minimum speeds are observed for 500 MB tarballs at level 3 and level 22, regardless of file type.
        \item  \textbf{Minimum} The pdf files took the least compression time, ranging from 3 %for c5.2xl
        to 119 %for t3.xl 
        seconds for 50 MB tarballs and 14 %for c5.2xl
        to 1000 %for t3.xl 
        seconds for 500 MB tarballs across all levels. %(refer to Table~\ref{tab:my-tablea}).
        \item \textbf{Maximum} The xml files took the highest compression time, ranging from 5 to 693 %for t3.xl
            seconds for 50 MB tarballs and 10 to 6118 %for t3.xl
            seconds for 500 MB tarballs across all levels. %(refer to Table~\ref{tab:my-tablec}).
        \item \textbf{Distribution} Up to compression level 15, the time taken for all file types was almost similar, significantly increasing after level 15.
        For the pdf files, compression time shows a little improvement from 0-155 seconds between levels 3-15, with a maximum increase of 16 to 379 seconds after level 15.
        For the xml files, compression time shows a little improvement from 0-112 seconds between levels 3-15, with a maximum increase of 40 to 2935 seconds after level 15.
        \item \textbf{Optimum} Level 9 provides a sweet spot, offering a good compression time.
        \[\Delta_{3 \text{--} 22} \gg \Delta_{9 \text{--} 22}\]
      \  \text{Maximum gap for pdf and xml is} \[(899, 6104) \gg (868, 6067)\]
        \text{Minimum gap for pdf and xml is} \[(69, 414) \gg (63, 404)\]
    \end{itemize}
\subsection{EC2 Instances}
    \begin{itemize}[label=\textbullet]
        \item \textbf{Minimum Rate} The c5.2xl instance, known for its CPU and memory resources, comes at a premium price of 0.34 USD per hour in Linux-based environments. It takes the shortest compression time among all other instances. The compression times for 500 MB tarballs of pdf, xls, and xml files at level 22 are 0.1772, 0.4856, and 1.1689 hours, respectively. For detailed results, refer to Figure~\ref{result:3}, Figure~\ref{fig:cost_combined},
        %Figure~\ref{fig:cost_doc}, ~\ref{fig:cost_pdf}, ~\ref{fig:cost_ppt}, ~\ref{fig:cost_xls}, ~\ref{fig:cost_xml}, 
        and the basic pricing analysis in Table~\ref{tab:my-tablep}.
        \item \textbf{Maximum Rate} The t3.xl instance is the cheapest among the instances, with a Linux-based pricing of 0.1664 USD per hour, and it takes the longest time for compression across all file types and sizes. The compression times for 500 MB tarballs of pdf, xls, and xml files at level 22 are 0.2578, 0.8017, and 1.6994 hours, respectively. For detailed results, refer to Figure~\ref{result:3}, Figure~\ref{fig:cost_combined},
        and the basic pricing analysis in Table~\ref{tab:my-tablep}.
        \item \textbf{Optimum} The c5.xl instance offers a better price compared to m5.xl, c5.2xl, t3.xl, and t2.xl (refer to the basic pricing analysis in Table~\ref{tab:my-tablep}).
    \end{itemize}
\begin{table}[h!]
\centering
 \resizebox{\columnwidth}{!}{%
\begin{tabular}{|c|c|c|c|c|c|c|c|}
\hline
\multicolumn{2}{|c|}{} & \multicolumn{3}{c|}{Time Taken (hours)} & \multicolumn{3}{c|}{Effective Cost (\$) } \\ \hline
Instance type & \shortstack{Pricing \\ (\$/hr)} & pdf & xls & xml & pdf & xls & xml \\ \hline
c5.2xl & 0.34 & 0.1772 & 0.4856 & 1.1689 & 0.0602 & 0.1651 & 0.3974 \\ \hline
c5.xl & 0.17 & 0.1831 & 0.5700 & 1.1914 & 0.0311 & 0.0969 & 0.2025 \\ \hline
m5.xl & 0.192 & 0.1944 & 0.5833 & 1.29 & 0.0373 & 0.1119 & 0.24768 \\ \hline
t3.xl & 0.1664 & 0.2578 & 0.8017 & 1.6994 & 0.04289 & 0.1334 & 0.28278 \\ \hline
t2.xl & 0.1856 & 0.2175 & 0.7172 & 1.4111 & 0.040368 & 0.1331 & 0.2619 \\ \hline
\end{tabular}
 }
% \vspace{0.5em}
\caption{Basic price calculation for 500 MB tar of pdf, xls, and xml files.}
\label{tab:my-tablep}
\end{table}
\noindent\textbf{Recommendation} The compression ratio and compression time results for Level 9 indicate that it balances achieving a good compression ratio and maintaining a reasonable compression time. Therefore, Level 9 is a sweet spot, offering a good compromise between compression ratio and time. So, the overall suggestion is to use Level 9 in the c5.xl instance.

\label{sec: challenges and future directions}

\section{Future Work}
Based on our observations and findings, we have identified the following areas that could serve as potential future research directions.
\begin{itemize}
    \item Optimize Zstandard compression for specific use cases through tailored compression-level experiments.
    \item Fine-tune compression at lower levels, such as level 9, for enhanced performance without compromising compression ratios.
    \item Explore parallel compression techniques to accelerate processing, especially with larger datasets.
    \item Conduct cost-effectiveness analyses across varied workloads to optimize resource allocation.
    \item Expand benchmarking efforts to include a wider range of EC2 instance types for a comprehensive performance evaluation.
    \item Validate findings in real-world production environments to ensure practical implementation and optimization strategies.
\end{itemize}

\section{Conclusion}
\label{sec:conclusion}

This study highlights the significant impact of compression level and type of EC2 instance on compression time and cost. The experiments demonstrate that pdf files exhibit the least variation in compression ratios, whereas xml files show the highest. Compression times were the least at the lowest compression levels, with times increasing proportionally to file size. Among the EC2 compute instances, the c5.2xl instance provided the fastest compression times but at a higher cost, while the t3.xl instance was the most economical but the slowest. The c5.xl instance struck a balance between cost and performance.
Level 9 compression balances compression ratio and time, making it an optimal choice. These findings emphasize the importance of selecting the appropriate compression level and instance type to optimize compression efficiency and cost. 

\section*{Acknowledgment}
We thank Dhruva Inc for its support of this research. Its funding and resources made the data collection and analysis possible, and its guidance helped us carry the work through to completion.

%    \balance
% \bibliographystyle{ACM-Reference-Format}
% \bibliography{refs}
\bibliographystyle{unsrt}
\bibliography{refs}

\end{document}